\documentclass[a4paper,11pt]{article}
\pdfoutput=1
\usepackage{jhepstyle}
\makeatletter
\gdef\@fpheader{}
\makeatother
\usepackage[T1]{fontenc}
\usepackage{lmodern}
\usepackage{amsthm,mathtools,bm,booktabs,multirow,tikz,xcolor,enumitem}
\usepackage{cite}
\usepackage{microtype}
\usetikzlibrary{decorations.pathmorphing,decorations.markings,arrows.meta,calc}

\graphicspath{{figures/}}

\newcommand{\nt}{\tilde\nu}
\newcommand{\dd}{\mathrm{d}}
\newcommand{\ii}{\mathrm{i}}
\newcommand{\cT}{\mathcal{T}}
\newcommand{\cA}{\mathcal{A}}

\newcommand{\Ft}{{}_2\widetilde{F}_1}
\newcommand{\bk}{\mathbf{k}}
\newcommand{\bq}{\mathbf{q}}
\newcommand{\bx}{\mathbf{x}}
\newcommand{\FP}{\operatorname{FP}}
\renewcommand{\aa}{\mathsf{a}}
\newcommand{\bb}{\mathsf{b}}
\newcommand{\cc}{\mathsf{c}}
\newcommand{\kT}{k_{T}}

\theoremstyle{plain}

\theoremstyle{remark}

\definecolor{c1}{HTML}{1F4E79}
\definecolor{c2}{HTML}{B03A2E}
\definecolor{c3}{HTML}{2E7D32}

\title{\boldmath The massive scalar triangle in de Sitter}

\author[a]{Qi Chen,}
\affiliation[a]{Kavli Institute for Theoretical Sciences, University of Chinese Academy of Sciences,\\Beijing 100190, China}
\author[b]{Zhehan Qin,}
\affiliation[b]{Department of Applied Mathematics and Theoretical Physics, University of Cambridge, Wilberforce Road, Cambridge, CB3 0WA, UK}
\author[c]{and Yuan Yin}
\affiliation[c]{School of Physics, Korea Institute for Advanced Study, Seoul 02455, Korea}
\emailAdd{chenqi25@ucas.ac.cn}\emailAdd{zq242@cam.ac.uk}\emailAdd{yinyuan@kias.re.kr}

\abstract{Loop corrections to cosmological correlators probe the quantum dynamics of interacting fields in de Sitter space and play an important role in cosmological collider physics. However, the analytic structure of loop diagrams beyond the bubble topology remains poorly understood for generic internal masses.
In this work, we present a three-dimensional radial spectral representation for the triangle diagram contributing to the inflaton bispectrum. Using this integral representation, we study the dimensionless shape as a function of $x=k_1/k_T$ at fixed physical $z=k_3/k_T$, with $k_T\equiv k_1+k_2+k_3$. We find that this shape function is analytic away from the two branch cuts linking the soft limits $x\to 0$ and $x\to 1-z$ to the total energy singularity $x\to\infty$. For a heavy scalar in the loop, we further determine the leading nonanalytic terms of the shape at all three branch points, and derive a double-subtracted dispersion integral that expresses the full shape in terms of its discontinuity along the branch cuts. At physical momenta, the representation also enables efficient numerical evaluation of the full triangle for any positive internal scalar mass, providing bispectrum templates for future searches for primordial non-Gaussianity.}

\begin{document}
\maketitle
\flushbottom

\section{Introduction}
\label{sec:intro}
Cosmological correlators provide us with a unique window into the particle physics of the early Universe. In the framework of quasi-single field inflation \cite{Chen:2009zp}, particles with masses comparable to the Hubble parameter $H$ can be produced from the vacuum due to the time-dependent inflationary background, which is well approximated by de Sitter (dS) space in the slow-roll limit.
Through their interactions with the inflaton, these particles can leave characteristic signatures in the connected three- and higher-point functions of the primordial curvature perturbation, which encode primordial non-Gaussianity (PNG).
Specifically, a heavy particle with $m\gtrsim H$ can induce an oscillation in the logarithm of the soft-to-hard momentum ratio,\footnote{Nevertheless, see \cite{Aoki:2026smw} for an exclusion rule where such oscillations vanish in the presence of heavy fields.} and the oscillation frequency encodes the mass of this particle, while the angular dependence encodes its spin. This is the core idea of cosmological collider (CC) physics~\cite{Chen:2009zp,Baumann:2011nk,Noumi:2012vr,Arkani-Hamed:2015bza,Lee:2016vti}, and has motivated a growing number of searches for CC signals in observations of the cosmic microwave background (CMB) and large-scale structure (LSS)~\cite{Cabass:2024wob,Sohn:2024xzd,Suman:2025tpv,Kumar:2026dih,Philcox:2025wts,Green:2026yev,Philcox:2026tjj,Kumar:2026ogn,Suman:2025vuf}. Linking current and future observations to the underlying particle physics then requires a better understanding of cosmological correlators, especially those involving massive exchange.

Over the past decades, substantial progress has been made in developing analytical methods for computing these correlators. Well-established methods include the cosmological bootstrap and differential equations from a boundary perspective~\cite{Arkani-Hamed:2018kmz,Baumann:2019oyu,Baumann:2020dch,Baumann:2022jpr,Pimentel:2022fsc,Jazayeri:2022kjy,Qin:2022fbv,Qin:2023ejc,Wang:2022eop,Arkani-Hamed:2023kig,Arkani-Hamed:2023bsv}, Mellin--Barnes (MB) and partial Mellin--Barnes (PMB) representations for the bulk integrals~\cite{Sleight:2019mgd,Sleight:2019hfp,Sleight:2020obc,Sleight:2021plv,Premkumar:2021mlz,Qin:2022lva,Qin:2022fbv}, spectral decomposition of bulk two-point functions~\cite{Marolf:2010zp,Xianyu:2022jwk,Loparco:2023rug,Werth:2024mjg}, and dispersion integrals that construct correlators from their discontinuities~\cite{Liu:2024xyi,Chowdhury:2026upp,Das:2026vfv}. See also \cite{Wang:2021qez,Werth:2023pfl,Pinol:2023oux,Borinsky:2026roj,McCune:2026vqb,Ahmed:2026xek,Ahmed:2026eve,Chen:2026iwf} for various numerical methods and \cite{Pajer:2020wnj,Pajer:2020wxk,Cabass:2021fnw,Hillman:2021bnk,Wang:2025qfh,Ma:2026gdh,Baumann:2026atn,Stefanyszyn:2024msm,Chen:2023iix,Grimm:2024tbg,Donath:2024utn,Belrhali:2026ktb,Belrhali:2026rkn,Belrhali:2026jqe,Belrhali:2026ygh,Chowdhury:2025ohm,Chowdhury:2025nnk,Chen:2026dqp,Arundine:2026fbr,Sachs:2026gcr,Grafe:2026dqn} for an incomplete list of references. With these developments, analytical or numerical results are now available for a broad class of cosmological correlators involving massive exchange at both the tree~\cite{Arkani-Hamed:2018kmz,Baumann:2019oyu,Baumann:2020dch,Baumann:2022jpr,Pimentel:2022fsc,Jazayeri:2022kjy,Qin:2022fbv,Qin:2023ejc,Wang:2022eop,Xianyu:2023ytd,Aoki:2024uyi,Liu:2024str,Chen:2024glu,Xianyu:2025lbk,Jazayeri:2025vlv,Cheung:2025dmc,Qin:2025xct,Arundine:2026myr,Grafe:2026avi,Chen:2026khu,Ahmed:2026qtc,Aoki:2026nqr,Qin:2026tnr,Cheung:2026wrz} and loop levels~\cite{Xianyu:2022jwk,Qin:2024gtr,Zhang:2025nzd,Cespedes:2025ple,Grafe:2026qsm,Aoki:2026vbc,Liu:2026jzn,Borinsky:2026roj,McCune:2026mem,Qin:2026tnr,Ahmed:2026xek}.
In some multifield models, the tree-level bispectrum can also be computed to all orders in the quadratic mixing between the inflaton and a massive field~\cite{Huenupi:2026abj,Huenupi:2026aqc,Huenupi:2026jcv,Wang:2026lff,Pinol:2026xnl,Belrhali:2026uxn,Pinol:2026hey,Chen:2026khu,Garcia-Saenz:2026von,Chattopadhyay:2026jlq}.

Despite these advances, most of the results for correlators with general massive exchanges are limited to either tree level or bubble-like topologies. Although loop corrections to cosmological correlators have been studied for a long time~\cite{Weinberg:2005vy,Senatore:2009cf,Marolf:2010nz}, calculations of these massive loop diagrams remain difficult. At one loop, only partial results beyond bubbles, namely CC signals in the soft expansion, are available in closed form for generic masses~\cite{Qin:2023bjk,Qin:2023nhv,Qin:2026yuo,McCune:2026vqb}.

In CC physics, one-loop processes give the leading contributions from fermions or fields carrying conserved charges, and could receive further enhancement from a helicity-dependent chemical potential~\cite{Chen:2018xck,Wang:2019gbi,Wang:2020ioa,Sou:2021juh,Tong:2022cdz,An:2025mdb} which also makes the computation more complicated \cite{Qin:2022lva,Aoki:2026smw,Han:2026dns,Song:2026zfo}. 
In particular, triangle diagrams naturally arise in particle physics models~\cite{Chen:2016nrs,Chen:2016uwp,Chen:2016hrz,Lu:2019tjj,Hook:2019zxa,Hook:2019vcn,Kumar:2018jxz,Lu:2021gso,Cui:2021iie,Bodas:2025vpb,Aoki:2026olh,You:2026xoq,Chen:2018xck,Wang:2019gbi,Wang:2020ioa,Tong:2022cdz}.
One may expect the simplest loop process to be the bubble. However, the triangle could be equally important.
Consider the three-point function (bispectrum) of the inflaton fluctuation $\varphi$. A bubble would require both a cubic interaction between $\varphi$ and massive fields and a quartic interaction. Then three insertions of the same cubic interaction generate a triangle diagram contributing to the three-point function. Depending on the relative strengths of the cubic and quartic interactions, this triangle diagram could be nonnegligible.

Very recently, the full bispectrum from a generic massive triangle has been computed numerically in \cite{Borinsky:2026roj,McCune:2026vqb,Ahmed:2026xek}. Nevertheless, many properties of the triangle diagram in dS remain unclear. Numerical results are important and useful in applications, but usually offer little direct insight into the underlying physics. For instance, one deep question is to understand the analytic structure of correlators in complex momentum space. This would require analytic continuation to unphysical regions where the original expressions and the numerical algorithm could become invalid. Therefore, it is desirable to have a new method that allows for a fast numerical evaluation, and also provides further understanding of general structures of loop-level correlators in dS. For this purpose, we propose an integral representation for triangle diagrams suitable for both targets.

In this paper, we compute the one-loop triangle contribution to the bispectrum of a massless inflaton fluctuation $\varphi$ coupled to a scalar $\sigma$ of mass $m>0$ through the interaction
\begin{equation}
\mathcal L_{\mathrm{int}}=\frac{g}{2}a^3\varphi'\sigma^2,
\label{eq:int}
\end{equation}
with a prime denoting a derivative with respect to conformal time.
We take both fields to be in the Bunch--Davies (BD) vacuum on a fixed dS background with scale factor $a(\tau)=-1/(H\tau)$. With the momentum-conserving delta function suppressed, we write the contribution of the triangle in Fig.~\ref{fig:diagram} as $g^3B(k_1,k_2,k_3)$, where $k_j=|\bk_j|$.

To proceed, we Wick rotate the three vertex times and express the Schwinger--Keldysh (SK) propagators in terms of Green's functions in Euclidean anti-de Sitter (EAdS) space~\cite{Sleight:2020obc,Sleight:2021plv,DiPietro:2021sjt}.
For equal internal masses, all terms that mix the two EAdS boundary conditions cancel in the sum over the eight SK assignments, leaving two EAdS triangle diagrams.
Using the radial spectral representation of each internal propagator~\cite{Raju:2010by,Costantino:2020vdu}, we evaluate the three vertex integrals and the spatial loop integral analytically. The resulting representation of the full triangle bispectrum at general physical momenta is
\begin{align}
B(k_1,k_2,k_3)={}&-\frac{H^3}{8k_1k_2k_3}\int_0^\infty\dd p_1\dd p_2\dd p_3\,\cA(\chi_1,\chi_2,\chi_3)\nonumber\\
&\quad\times\sum_{\mu=\pm\ii\nt}
V_\mu(k_1;p_2,p_3)V_\mu(k_2;p_1,p_3)V_\mu(k_3;p_1,p_2),
\label{eq:main}
\end{align}
where $p_j$ is the radial spectral parameter of the internal line opposite vertex $j$ and $\nt\equiv \sqrt{m^2/H^2-9/4}$.
All dependence on the mass of $\sigma$ resides in the three vertex functions $V_\mu$, expressed in terms of regularized hypergeometric functions in \eqref{eq:VtoF}. The kernel $\cA$ in \eqref{eq:area}, with arguments given in \eqref{eq:chis}, comes from the three-dimensional flat space triangle integral~\cite{Davydychev:1997wa,Bourjaily:2019exo}.

The integral representation \eqref{eq:main} allows us to study the triangle bispectrum at complex momenta. Writing $\kT\equiv k_1+k_2+k_3$, we fix $0<z\equiv k_3/\kT<1/2$ and consider the dimensionless shape function $\mathcal S_z(x) = (k_1k_2k_3)^2B/H^3$ as a function of $x\equiv k_1/\kT$.
For $\sigma$ in both the principal and complementary series, we find that $\mathcal S_z(x)$ is analytic away from the two real cuts $(-\infty,0]\cup[1-z,+\infty)$, as shown in Fig.~\ref{fig:pana}. In particular, each branch point has a clear physical interpretation: the two finite branch points $x\to 0$ and $x\to 1-z$ correspond to the soft limits $k_1\to 0$ and $k_2\to 0$, respectively, while the branch point at infinity corresponds to the total energy singularity $k_T\to 0$ with $k_3/\kT=z$ fixed. Using the method of regions~\cite{Beneke:1997zp}, we determine the leading nonanalytic terms near the two soft branch points, recovering the known results of CC signals in the squeezed limit \cite{Qin:2026yuo}. 
For the total energy singularity at infinity, we also identify the leading asymptotic behavior proportional to $x\log x$, whose coefficient is independent of the internal mass. 
These results motivate a double-subtracted dispersion relation for the full shape. Using the crossing symmetry $\mathcal S_z(x)=\mathcal S_z(y)$ with $y\equiv k_2/\kT=1-z-x$, we obtain
\begin{equation}
\mathcal S_z(x)=\frac{xy}{2\pi\ii}
\int_{1-z}^{\infty}\!\dd s\,
\frac{\operatorname{Disc}\mathcal S_z(s)}{s(1-z-s)}
\left(\frac{1}{s-x}+\frac{1}{s-y}\right),
\label{eq:intro-dispersion}
\end{equation}
with the discontinuity defined as $\operatorname{Disc}\mathcal S_z(s)\equiv \mathcal S_z(s+\ii0)-\mathcal S_z(s-\ii0)$.

The integral representation also extends to the complementary series by continuation in the internal mass. At physical momenta, computing the full triangle shape for both light and heavy fields requires only a three-dimensional spectral integral.
Our results agree with independent numerical calculations~\cite{Borinsky:2026roj,McCune:2026vqb}, and the benchmarks show that our method offers a significant computational advantage.

The rest of this paper is organized as follows. 
In Sec.~\ref{sec:setup}, we set up the triangle calculation in the SK formalism. We perform the Wick rotation in Sec.~\ref{sec:eads} and derive the radial spectral representation \eqref{eq:main} in Sec.~\ref{sec:hyp}. Using this representation, we 
examine the analytic structure of the bispectrum in momentum space in Sec.~\ref{sec:analyticity}, and then study its mass dependence in Sec.~\ref{sec:analytic}. Finally, we present the numerical method and bispectrum shapes in Sec.~\ref{sec:numerics}, and we conclude in Sec.~\ref{sec:conclusions}. There are three appendices following the main text.
App.~\ref{app:special-functions} collects useful identities of special functions. App.~\ref{app:flattri} evaluates the flat space triangle integral, and App.~\ref{app:bounds} derives the vertex function and the bounds used for analytic continuation.

\section{Conventions and setup}
\label{sec:setup}

We work in the Poincar\'e patch of dS space, where the metric reads $\dd s^2=a^2(\tau)(-\dd\tau^2+\dd\bx^2)$ with the scale factor $a=-1/(H\tau)$ and the conformal time $\tau<0$. From here on, we set $H=1$. With the BD initial condition assumed, the massless inflaton $\varphi$ and the massive scalar field $\sigma$ with mass $m$ have mode functions
\begin{equation}
\varphi_k(\tau)=\frac{(1+\ii k\tau)\,e^{-\ii k\tau}}{\sqrt{2k^3}}
\end{equation}
and
\begin{equation}
\sigma_k(\tau)=\frac{\sqrt\pi}{2}\,e^{-\pi\nt/2}\,(-\tau)^{3/2}\,H^{(1)}_{\ii\nt}(-k\tau),\qquad \nt\equiv\sqrt{m^2-\frac94},
\label{eq:sigma}
\end{equation}
respectively. Here we have introduced the mass parameter $\nt$, which is positive for principal series fields with $m>3/2$. For the complementary series fields with $0<m<3/2$, we set $\nt=-\ii\nu \equiv -\ii \sqrt{9/4-m^2}$ by analytic continuation.

We use the SK formalism \cite{Schwinger:1960qe,Feynman:1963fq,Keldysh:1964ud,Weinberg:2005vy} to compute cosmological correlators. Following the notation of \cite{Chen:2017ryl}, every bulk vertex carries an SK index $\pm$. The bulk-to-boundary propagators of $\varphi$ (with a time derivative) are
\begin{equation}
K'_+(k,\tau)\equiv\partial_\tau\big[\varphi_k(0)\,\varphi^*_k(\tau)\big]=\frac{\tau\,e^{\ii k\tau}}{2k},\qquad K'_-(k,\tau)=\big[K'_+(k,\tau)\big]^*,
\label{eq:K}
\end{equation}
and the bulk-to-bulk propagators of $\sigma$ are
\begin{align}
\label{eq:Dprops1}
&D_{-+}(k;\tau_1,\tau_2)=\sigma_k(\tau_1)\sigma_k^*(\tau_2),\qquad D_{+-}(k;\tau_1,\tau_2)=[D_{-+}(k;\tau_1,\tau_2)]^*,\\
\label{eq:Dprops2}
&D_{\pm\pm}(k;\tau_1,\tau_2)=\theta(\tau_1-\tau_2)\,D_{\mp\pm}(k;\tau_1,\tau_2)+\theta(\tau_2-\tau_1)\,D_{\pm\mp}(k;\tau_1,\tau_2).
\end{align}

\begin{figure}[t]
\centering
\includegraphics[width=0.6\linewidth]{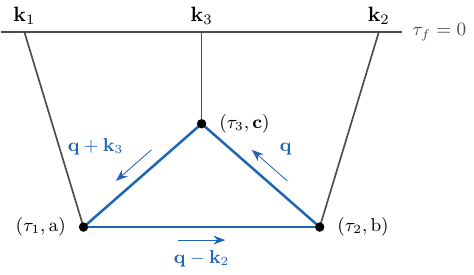}
\caption{The triangle diagram. Thin lines are $\varphi'$ bulk-to-boundary propagators ending on the late-time surface $\tau_f=0$; thick lines are $\sigma$ propagators. Each vertex carries a conformal time and an SK index. Arrows alongside the internal lines indicate the momentum routing. All external momenta are taken to be incoming.}
\label{fig:diagram}
\end{figure}

At leading order in perturbation theory, three insertions of the interaction \eqref{eq:int} generate the one-loop triangle diagram contributing to the bispectrum, as shown in Fig.~\ref{fig:diagram}. We write its contribution as $\langle\varphi_{\bk_1}\varphi_{\bk_2}\varphi_{\bk_3}\rangle_{\triangle}=(2\pi)^3\delta^3(\bk_1+\bk_2+\bk_3)\,g^3B$, where $B$ is given by
\begin{align}
B={}&\sum_{\aa,\bb,\cc=\pm}(-\ii\aa\bb\cc)\int_{-\infty}^0\left[\prod_{j=1}^3\dd\tau_j\,a^3(\tau_j)\right]K'_\aa(k_1,\tau_1)K'_\bb(k_2,\tau_2)K'_\cc(k_3,\tau_3)\nonumber\\
&\quad\times\int\!\frac{\dd^3\bq}{(2\pi)^3}\,D_{\bb\cc}(|\bq|;\tau_2,\tau_3)\,D_{\aa\cc}(|\bq+\bk_3|;\tau_1,\tau_3)\,D_{\aa\bb}(|\bq-\bk_2|;\tau_1,\tau_2).
\label{eq:Bdef}
\end{align}
We note that the bispectrum $B$ is UV convergent. In the deep UV, the curvature of spacetime becomes negligible, and the integral reduces to a flat-space triangle diagram with massless propagators, well known to be UV finite. The derivative coupling of the inflaton also ensures IR convergence, provided that the internal field $\sigma$ remains massive.

\section{From SK to EAdS}
\label{sec:eads}
For reasons that will become apparent shortly, we apply Wick rotations to all the time integrals. The $\ii\epsilon$ prescription in \eqref{eq:Bdef} fixes the direction of each rotation. For a vertex with SK index $\aa_j$, the contour starts at $-\infty(1-\ii\aa_j\epsilon)$, and we set $\tau_j=\ii\aa_j r_j$, where $r_j>0$ is the EAdS radial coordinate. The late-time limit $\tau_j\to0$ corresponds to $r_j\to0^+$ at the EAdS boundary. This rotation converts the external oscillatory factors $e^{\ii\aa_j k_j\tau_j}$ into decaying exponentials $e^{-k_jr_j}$.\footnote{For vertices on the same SK branch, the mode functions are analytically continued within each time-ordered region, preserving the ordering on the original real contour, namely $\theta(\tau_i-\tau_j)=\theta(|\tau_j|-|\tau_i|)$ becomes $\theta(r_j-r_i)$. The step functions themselves are not evaluated at complex arguments.} We first work in the mass range where the individual rotated branches converge; the continuation to light fields will be discussed in Sec.~\ref{sec:analytic}. 

For the three bulk-to-boundary propagators \eqref{eq:K}, including the scale factors at each vertex, the appropriate Wick rotation gives
\begin{equation}
(\ii\aa)\int_{-\infty}^0\dd\tau\,a^3K'_\aa(k,\tau)\,(\cdots)=\int_0^\infty\dd r\,\frac{e^{-kr}}{2k\,r^2}\,(\cdots)\Big|_{\tau=\ii\aa r}.
\label{eq:vertexrot}
\end{equation}
Meanwhile, the bulk-to-bulk propagators \eqref{eq:Dprops1} and \eqref{eq:Dprops2} for the three internal lines after Wick rotation can be expressed as linear combinations of EAdS Green's functions with boundary scalings $r^{\Delta_\pm}$, with scaling dimensions $\Delta_\pm=3/2\pm\ii\nt$~\cite{Sleight:2020obc,Sleight:2021plv,DiPietro:2021sjt}. More explicitly, the EAdS Green's functions in momentum space are given by
\begin{equation}
G_\pm(q;r,r')\equiv(rr')^{3/2}\,I_{\pm\ii\nt}(qr_<)\,K_{\ii\nt}(qr_>),\qquad r_<=\min(r,r'),\quad r_>=\max(r,r'),
\label{eq:G}
\end{equation}
and the Wick-rotated dS propagators can be expressed as
\begin{align}
\label{eq:Drot1}
D_{\pm\mp}(q;\pm\ii r,\mp\ii r')
&=\frac{G_-(q;r,r')-G_+(q;r,r')}{2\ii\sinh\pi\nt},\\
\label{eq:Drot2}
D_{\pm\pm}(q;\pm\ii r,\pm\ii r')
&=-\frac{e^{\pi\nt}\,G_\pm(q;r,r')-e^{-\pi\nt}\,G_\mp(q;r,r')}{2\sinh\pi\nt},
\end{align}
where we have used the Bessel identities \eqref{eq:besselkdef}, \eqref{eq:hankel1rot}, and \eqref{eq:hankel2rot}.

Inserting \eqref{eq:vertexrot} into \eqref{eq:Bdef} gives the integral after Wick rotation
\begin{align}
B={}&\int_0^\infty\prod_{j=1}^3\frac{\dd r_j\,e^{-k_jr_j}}{2k_jr_j^2}
\int\!\frac{\dd^3\bq}{(2\pi)^3}\sum_{\aa,\bb,\cc=\pm}
D_{\bb\cc}(|\bq|;\ii\bb r_2,\ii\cc r_3)\nonumber\\
&\quad\times
D_{\aa\cc}(|\bq+\bk_3|;\ii\aa r_1,\ii\cc r_3)\, D_{\aa\bb}(|\bq-\bk_2|;\ii\aa r_1,\ii\bb r_2).
\label{eq:Brot}
\end{align}
The factor $-\ii\aa\bb\cc$ in \eqref{eq:Bdef} has been absorbed by the three applications of \eqref{eq:vertexrot}, so the SK indices appear only in the three bulk-to-bulk propagators.

Next, substituting \eqref{eq:Drot1} and \eqref{eq:Drot2} into the remaining SK sum in \eqref{eq:Brot}, we find a huge simplification, as all mixed products of $G_+$ and $G_-$ cancel:
\begin{align}
&\sum_{\aa,\bb,\cc=\pm}D_{\bb\cc}(|\bq|;\ii\bb r_2,\ii\cc r_3)D_{\aa\cc}(|\bq+\bk_3|;\ii\aa r_1,\ii\cc r_3)\,
 D_{\aa\bb}(|\bq-\bk_2|;\ii\aa r_1,\ii\bb r_2)\nonumber\\
=&-\sum_{\aa=\pm}G_\aa(|\bq|;r_2,r_3)\,G_\aa(|\bq+\bk_3|;r_1,r_3)\,
G_\aa(|\bq-\bk_2|;r_1,r_2).
\label{eq:collapse}
\end{align}
Here and in subsequent sums over EAdS contributions, $\aa=\pm$ labels the scaling dimension $\Delta_\aa=3/2+\ii\aa\nt$ and should not be confused with the SK index denoted by the same symbol. 
This simplification is special to the equal-mass case. For generic unequal internal masses, the SK sum gives a linear combination of the eight possible products of $G_+$ and $G_-$.

For later convenience, we introduce the rescaled EAdS Green's function for a generic complex parameter $\mu$,
\begin{equation}
g_\mu(q;r,r')\equiv I_\mu(qr_<)K_\mu(qr_>),
\end{equation}
so that $G_\aa(q;r,r')=(rr')^{3/2}g_{\ii\aa\nt}(q;r,r')$.
Substituting \eqref{eq:collapse} into \eqref{eq:Brot} then gives
\begin{equation}
B=\cT_{+\ii\nt}+\cT_{-\ii\nt},
\label{eq:eadspair}
\end{equation}
where
\begin{align}
\cT_\mu(k_1,k_2,k_3)
={}&-\int_0^\infty\prod_{j=1}^3\frac{\dd r_j\,r_j e^{-k_jr_j}}{2k_j}
\int\!\frac{\dd^3\bq}{(2\pi)^3}\,g_\mu(|\bq|;r_2,r_3)\nonumber\\
&\quad\times g_\mu(|\bq+\bk_3|;r_1,r_3)\,g_\mu(|\bq-\bk_2|;r_1,r_2).
\label{eq:Tmu}
\end{align}
In particular, for real $\nt$, $\cT_{-\ii\nt}=\cT_{\ii\nt}^*$ and thus $B=2\operatorname{Re}\cT_{\ii\nt}$. For the complementary case with the mass parameter $0<\nu<3/2$, $B=\cT_\nu+\cT_{-\nu}$.

The major task is therefore to evaluate $\cT_\mu$ in \eqref{eq:Tmu}. Before this, however, we make a comment on the role of conformal symmetry on the boundary.

The interaction \eqref{eq:int} singles out the time direction and thus breaks dS boosts, which act as special conformal transformations on the boundary. Consequently, the usual special conformal Ward identities cannot be used to fix the shape of $B$. The relation to EAdS diagrams does not restore this symmetry. Before extracting the factors $(rr')^{3/2}$ from the bulk propagators, the vertex weight satisfies $r^{-2}e^{-kr}=-\partial_E[r^{-3}e^{-Er}]|_{E=k}$, where, at $E=k$, $r^{-3}e^{-Er}$ is the EAdS radial measure $r^{-4}$ times the bulk-to-boundary propagator $r\,e^{-kr}$ of a $\Delta=2$ field. Hence $\cT_\mu =  \partial_{E_1}\partial_{E_2}\partial_{E_3}\mathcal W_\mu|_{E_j=k_j} / (8k_1k_2k_3)$, where $\mathcal W_\mu$ is the auxiliary integral
\begin{align}
\mathcal W_\mu(E_1,E_2,E_3;k_1,k_2,k_3)\equiv &\int_0^\infty\prod_{j=1}^3\bigl(\dd r_j\,e^{-E_jr_j}\bigr)
\int\!\frac{\dd^3\bq}{(2\pi)^3}\,g_\mu(|\bq|;r_2,r_3)\nonumber\\
&\quad\times g_\mu(|\bq+\bk_3|;r_1,r_3)\,g_\mu(|\bq-\bk_2|;r_1,r_2).
\end{align}
At $E_j=k_j$, it is a standard EAdS three-point Witten diagram, whose momentum dependence (up to local terms) is constrained by conformal symmetry~\cite{Bzowski:2013sza}. The derivatives, however, vary $E_j$ at fixed spatial momenta, which probe the off-shell dependence of $\mathcal W_\mu$. This dependence, and hence the shape of $B$, cannot be determined from the conformal three-point function alone.

\section{Radial spectral representation of the triangle}
\label{sec:hyp}

After the Wick rotation $\tau_j=\ii\aa_j r_j$, the conformal time integrals in dS become radial integrals in EAdS. The triangle integral \eqref{eq:Tmu} thus involves three radial integrals and a three-dimensional loop-momentum integral. In the following, we will reduce this complicated six-dimensional integral to a much simpler three-dimensional integral over positive spectral parameters of the three internal lines, with an integrand consisting of elementary functions together with three regularized hypergeometric functions.

The key observation is that the rescaled EAdS propagator $g_\mu$ is the Green's function of the radial operator $\mathcal D^\mu_r$ with respect to the measure $r\dd r$, satisfying
\begin{equation}
\mathcal D^\mu_r g_\mu(q;r,r')=\frac{\delta(r-r')}{r},\qquad \mathcal D^\mu_r \equiv -\partial_r^2-\frac{\partial_r}{r}+\frac{\mu^2}{r^2}+q^2.
\end{equation}
On the other hand, the Bessel function $J_\mu(pr)$ is an eigenfunction of $\mathcal D^\mu_r$ with eigenvalue $p^2+q^2$:
\begin{equation}
\mathcal D^\mu_r J_\mu(pr)=(p^2+q^2)J_\mu(pr).
\end{equation}
Therefore, at fixed $\mu$, we can expand $g_\mu$ in the radial modes $J_\mu(pr)$, labeled by $p>0$, and divide each mode by its eigenvalue $p^2+q^2$. For $\operatorname{Re}\mu>-1$ and $q,r,r'>0$, this gives \cite{Raju:2010by,Costantino:2020vdu}
\begin{equation}
g_\mu(q;r,r')=\int_0^\infty\dd p\;\frac{p\,J_\mu(pr)\,J_\mu(pr')}{p^2+q^2}.
\label{eq:hankel}
\end{equation}
For a direct check, see App.~\ref{app:bessel}.

Eq.~\eqref{eq:hankel} can be regarded as a radial spectral representation for the EAdS propagator, with positive spectral parameter $p$. It factorizes the dependence on $r$ and $r'$ in a symmetric way and puts all dependence on the momentum $q$ into the form of a flat space propagator $1/(q^2+p^2)$. We label each spectral parameter $p_j$ by the external vertex opposite its internal line. Each radial integral then involves the two Bessel functions attached to that vertex, and we define this integral to be the vertex function
\begin{align}
V_\mu(k;p,p')&\equiv\int_0^\infty\dd r\,r\,e^{-kr}J_\mu(pr)J_\mu(p'r)\nonumber\\
&=\frac{2\Gamma(\mu+\frac32)}{\sqrt\pi}\;\frac{k\,(pp')^{\mu}}{(k^2+p^2+p'^2)^{\mu+3/2}}\;
\Ft\!\left[\begin{matrix}\frac{2\mu+3}{4},\frac{2\mu+5}{4}\\
\mu+1\end{matrix}\middle|\frac{4p^2p'^2}{(k^2+p^2+p'^2)^2}\right],
\label{eq:VtoF}
\end{align}
where $\Ft$ is the regularized hypergeometric function defined in App.~\ref{app:hypergeometric}. The evaluation of this integral follows from the angular representation in App.~\ref{app:bounds}.

After the three radial integrations, the original integral \eqref{eq:Tmu} takes the factorized form
\begin{align}
\cT_\mu={}&-\frac{1}{8k_1k_2k_3}\int_{0}^\infty\prod_{\ell=1}^3(\dd p_\ell\,p_\ell)\,V_\mu(k_1;p_2,p_3)\,V_\mu(k_2;p_1,p_3)\,V_\mu(k_3;p_1,p_2)\nonumber\\
&\quad\times\int\!\frac{\dd^3\bq}{(2\pi)^3}\,
\frac{1}{(q^2+p_1^2)\,(|\bq+\bk_3|^2+p_2^2)\,(|\bq-\bk_2|^2+p_3^2)}.
\label{eq:specfac}
\end{align}
The remaining momentum integral is a three-dimensional triangle with masses $p_1,p_2,p_3$, whose closed form is known~\cite{Davydychev:1997wa,Bourjaily:2019exo}, and a self-contained derivation using Feynman parameters is provided in App.~\ref{app:flattri}. For positive $p_{1,2,3}$, the result reads
\begin{equation}
I_\Delta\equiv \int\!\frac{\dd^3\bq}{(2\pi)^3}\,\frac{1}{(q^2+p_1^2)\,(|\bq+\bk_3|^2+p_2^2)\,(|\bq-\bk_2|^2+p_3^2)}=\frac{\cA(\chi_1,\chi_2,\chi_3)}{p_1p_2p_3},
\label{eq:tri3d}
\end{equation}
where
\begin{equation}
\cA=\frac{1}{8\pi(1+\chi_1+\chi_2+\chi_3)}
\frac{w\arccos w}{\sqrt{1-w^2}},\qquad
w=\frac{1+\chi_1+\chi_2+\chi_3}{\sqrt{2}\prod_{i=1}^3\sqrt{1+\chi_i}}
\label{eq:area}
\end{equation}
and
\begin{equation}
\chi_1=\frac{k_1^2+p_2^2+p_3^2}{2p_2p_3},\qquad
\chi_2=\frac{k_2^2+p_1^2+p_3^2}{2p_1p_3},\qquad
\chi_3=\frac{k_3^2+p_1^2+p_2^2}{2p_1p_2}.
\label{eq:chis}
\end{equation}
Substituting \eqref{eq:tri3d} into \eqref{eq:specfac}, we finally obtain the three-dimensional representation
\begin{align}
\cT_\mu(k_1,k_2,k_3)
&=-\frac{1}{8k_1k_2k_3}\int_{0}^{\infty}\dd p_1\dd p_2\dd p_3\,\cA(\chi_1,\chi_2,\chi_3)\nonumber\\
&\quad\times V_\mu(k_1;p_2,p_3)\,V_\mu(k_2;p_1,p_3)\,V_\mu(k_3;p_1,p_2),
\label{eq:hyp}
\end{align}
with the vertex function $V_\mu$ given in \eqref{eq:VtoF} and the function $\mathcal A$ given in \eqref{eq:area}. Combined with the other contribution with $\mu\to-\mu$, this gives the final integral representation of the triangle diagram in \eqref{eq:eadspair}, i.e., \eqref{eq:main} with all powers of $H$ restored.

\section{Analytic structure in momentum space}
\label{sec:analyticity}

The integral representation \eqref{eq:hyp} provides a convenient starting point for studying the analytic structure of the momentum dependence of the triangle diagram $B$, which we will investigate below. Notice that rotational invariance makes $B$ a function of the three momentum magnitudes $k_1,k_2,k_3$, while dilation symmetry fixes its overall scaling to $B(\lambda k_1,\lambda k_2,\lambda k_3)=\lambda^{-6}B(k_1,k_2,k_3)$ for $\lambda>0$.\footnote{Notice that, a priori, we have this dilation symmetry only for physical momenta. Outside the physical region, the function could be singular, as we will see very soon.} It is therefore natural to introduce the three dimensionless momentum ratios
\begin{equation}
x=\frac{k_1}{\kT},\qquad y=\frac{k_2}{\kT},\qquad z=\frac{k_3}{\kT},\qquad x+y+z\equiv 1,
\label{eq:variables}
\end{equation}
with the total energy defined as usual, $\kT\equiv k_1+k_2+k_3$. For a nondegenerate physical momentum triangle with $\bk_1+\bk_2+\bk_3=0$, the triangle inequalities imply $0<x,y,z<1/2$.\footnote{Boundary configurations, including the folded limit and the squeezed limit, can be approached from the interior of the physical region.}

We define the dimensionless shape function
\begin{equation}
\mathcal S(k_1,k_2,k_3)\equiv k_1^2k_2^2k_3^2\,B(k_1,k_2,k_3),
\label{eq:shape}
\end{equation}
which depends only on the momentum ratios $x,y,z$. We further fix $0<z<1/2$, so that $y=1-z-x$ from \eqref{eq:variables}. Thus the shape function \eqref{eq:shape} becomes a function of $x$ and the physical region is $1/2-z< x<1/2$. We then write $\mathcal S_z(x)\equiv\mathcal S(x,y,z)$.

In terms of these rescaled variables, the shape function has the following triple radial spectral representation obtained from \eqref{eq:hyp}
\begin{align}
\mathcal S_z(x)
&=-\frac{xyz}{8}\int_0^\infty\dd p_1\dd p_2\dd p_3\,\cA(\chi_1,\chi_2,\chi_3)\nonumber\\
&\quad\times\sum_{\mu=\pm\ii\nt}V_\mu(x;p_2,p_3)\,V_\mu(y;p_1,p_3)\,V_\mu(z;p_1,p_2),
\label{eq:Srep}
\end{align}
where we have rescaled each spectral parameter by $k_T$ and retained the notation $p_i$ for the resulting dimensionless variable. We will then study the analytic structure of $\mathcal S_z(x)$ from this integral representation, as a function of the complex variable $x$, in the rest of this section. For simplicity, we focus on the principal series case with $\nt>0$.

\subsection{Analytic continuation in \texorpdfstring{$x$}{x}}\label{sec:anacont}

At fixed $z$ and with $y=1-z-x$, we define the auxiliary function
\begin{align}
\mathcal S_z(x;\lambda){}&\equiv\mathcal S(\lambda x,\lambda y,\lambda z)\nonumber\\
&=-\frac{\lambda^3xyz}{8}\int_0^\infty\dd p_1\dd p_2\dd p_3\,\cA(\lambda x,\lambda y,\lambda z;p_1,p_2,p_3)\nonumber\\
&\quad\times\sum_{\mu=\pm\ii\nt}V_\mu(\lambda x;p_2,p_3)\,V_\mu(\lambda y;p_1,p_3)\,V_\mu(\lambda z;p_1,p_2),
\label{eq:Slam}
\end{align}
where the kernel $\cA(\lambda x,\lambda y,\lambda z;p_1,p_2,p_3)$ denotes the same function $\cA(\chi_1,\chi_2,\chi_3)$ of \eqref{eq:area}, with the $\chi_i$ in \eqref{eq:chis} evaluated at $(k_1,k_2,k_3)=(\lambda x,\lambda y,\lambda z)$. The $p_i$ are the same dimensionless spectral parameters as in \eqref{eq:Srep}.

We aim to use $\mathcal S_z(x;\lambda)$ to define the analytic continuation of $\mathcal S_z(x)$ by choosing a suitable $\lambda$ at each $x$. In addition, we require
\begin{equation}
\lambda x,\lambda y\in\mathbb C_+\equiv\{k\in\mathbb C:\operatorname{Re}k>0\},
\label{eq:fracrhp}
\end{equation}
which further implies $\lambda(1-z)=\lambda(x+y)\in \mathbb C_+$, thus $\lambda \in \mathbb C_+$ and $\lambda z\in \mathbb C_+$. In particular, at $\lambda=1$ the conditions \eqref{eq:fracrhp} reduce to $0<\operatorname{Re}x<1-z$ that contains the physical interval, where we recover $\mathcal S_z(x;1)=\mathcal S_z(x)$, as expected.

To establish analyticity of the auxiliary function $\mathcal S_z(x;\lambda)$, we first consider its integrand at fixed $p_i>0$. It is straightforward that for any $p,p'>0$ and $k\in\mathbb C_+$,
\begin{equation}
k^2+p^2+p'^2\notin(-\infty,0],\qquad
\frac{4p^2p'^2}{(k^2+p^2+p'^2)^2}\notin[1,\infty).
\end{equation}
Here the first condition ensures that the factor $1/(k^2+p^2+p'^2)^{\mu+3/2}$ stays in \eqref{eq:VtoF} on its principal branch, while the second condition keeps the argument of the regularized hypergeometric function away from its branch cut~\cite{DLMF}. Therefore, the three vertex functions $V_\mu$ in \eqref{eq:Slam} are analytic, so long as \eqref{eq:fracrhp} is satisfied.

Next we consider the kernel $\mathcal A$ in \eqref{eq:Slam}, which admits the integral representation
\begin{align}
\cA{}&=\frac{1}{8\sqrt2\pi\prod_{i=1}^3\sqrt{1+\chi_i}}\frac{\arccos w}{\sqrt{1-w^2}}\nonumber\\
{}&=\frac{\sqrt{2}}{16\pi\prod_{i=1}^3\sqrt{1+\chi_i}}
\int_0^\infty\frac{\dd u}{w+\cosh u},
\label{eq:kernelf}
\end{align}
with each $\sqrt{1+\chi_i}$ taking its principal value. This integral defines the analytic continuation of the $w$ dependence. Furthermore, we have numerically checked that\footnote{Our numerical results suggest that for every fixed $0<z<1/2$, there exists a family of allowed parameters $p_{1,2,3}$ and $\lambda x, \lambda y$, along which $w$ is real and approaches $-1$ from above.}
\begin{equation}
w|_{(k_1,k_2,k_3)=(\lambda x,\lambda y,\lambda z)}\notin(-\infty,-1]\quad \text{for any }p_{1,2,3}>0,\text{ }0<z<\frac12,\text{ and } \lambda x,\lambda y\in\mathbb C_+.
\label{eq:branchcon}
\end{equation}
Under this condition, the integrand in \eqref{eq:kernelf} is bounded on finite $u$ intervals, and is $O(e^{-u})$ as $u\to\infty$. For fixed $p_i>0$, both bounds are uniform on compact subsets of the region \eqref{eq:fracrhp}. 
Since each $1+\chi_i$ avoids $(-\infty,0]$ in this region, the factors $1/\sqrt{1+\chi_i}$ on their principal branches are also analytic there, so $\mathcal A(\lambda x,\lambda y,\lambda z;p_1,p_2,p_3)$ defined by the integral in \eqref{eq:kernelf} is analytic in this region.

Now we have shown the integrand for $\mathcal S_z(x;\lambda)$ in \eqref{eq:Slam} is analytic in the region \eqref{eq:fracrhp}. To prove the analyticity of the full integral, we give the following bound for $\mu=\pm\ii\nt$ in App.~\ref{app:bounds}, uniform on each compact subset $E$ of the region \eqref{eq:fracrhp}:
\begin{align}
&\bigl|\cA(\lambda x,\lambda y,\lambda z;p_1,p_2,p_3)\,
V_\mu(\lambda x;p_2,p_3)V_\mu(\lambda y;p_1,p_3)V_\mu(\lambda z;p_1,p_2)\bigr|\nonumber\\
&\quad\le C_E\,\cA(1,1,\tfrac{2z}{1-z};p_1,p_2,p_3)\,
V_0(1;p_2,p_3)V_0(1;p_1,p_3)V_0(\tfrac{2z}{1-z};p_1,p_2).
\label{eq:specintb}
\end{align}
Here the constant $C_E$ is independent of the spectral parameters $p_i$. The right hand side is integrable, and the prefactor $-\lambda^3xyz/8$ is bounded on $E$. Dominated integration therefore makes $\mathcal S_z(x;\lambda)$ analytic in both $x$ and $\lambda$ on \eqref{eq:fracrhp}.

To define the continuation of $\mathcal S_z(x)$ using $\mathcal S_z(x;\lambda)$, we must show that every $\lambda$ satisfying \eqref{eq:fracrhp} gives the same value.
For a given $x$, the condition \eqref{eq:fracrhp} defines an open, connected, and convex region in the complex $\lambda$-plane, whenever a solution exists. Furthermore, if $\lambda_0$ is in this allowed region, so is $t\lambda_0$ for any $t>0$, and we have, by rescaling the spectral parameters by $t$, that
\begin{equation}
\mathcal S_z(x;t\lambda_0)=\mathcal S_z(x;\lambda_0).
\end{equation}
The identity theorem in $\lambda$ then extends this equality from the ray $t\lambda_0$ to the whole connected open set of allowed values of $\lambda$. Thus $\mathcal S_z(x;\lambda)$ is independent of $\lambda$ at fixed $x$. For each $x$ for which \eqref{eq:fracrhp} admits a solution, we define the analytic continuation by
\begin{equation}
\mathcal S_z(x)\equiv\mathcal S_z(x;\lambda),\qquad
\lambda x,\,\lambda(1-z-x)\in\mathbb C_+.
\label{eq:contS}
\end{equation}

\begin{figure}[t]
\centering
\includegraphics[width=0.8\linewidth]{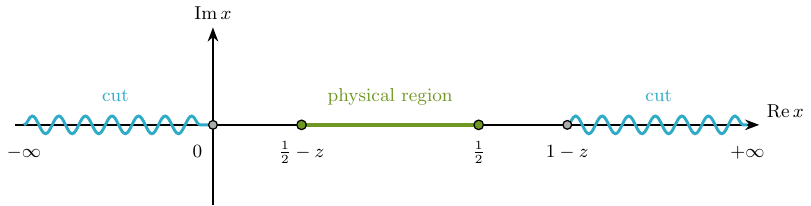}
\caption{Analytic structure of $\mathcal S_z(x)$ in the complex $x=k_1/\kT$ plane at fixed $0<z=k_3/\kT<1/2$. $\mathcal S_z(x)$ is analytic everywhere off the two blue cuts. The green segment marks the physical interval including its endpoints.}
\label{fig:pana}
\end{figure}

It remains to determine which $x$ admit such a choice of $\lambda$. The inequalities in \eqref{eq:fracrhp} depend only on its phase, so we can take $\lambda=e^{-\ii\theta}$ with $|\theta|<\pi/2$. For nonreal $x$, we can choose
\begin{equation}
\theta=\frac12\left[\arg x+\arg(1-z-x)\right]
\label{eq:fracph}
\end{equation}
with principal arguments. Since $x+(1-z-x)=1-z>0$, these arguments differ by strictly less than $\pi$.
With $\theta$ as in \eqref{eq:fracph}, the arguments of $\lambda x$ and $\lambda y$ both have magnitude $|\arg x-\arg y|/2<\pi/2$, so $\lambda=e^{-\ii\theta}$ satisfies \eqref{eq:fracrhp}.
For real $0<x<1-z$, we can take $\lambda=1$. On the remaining real rays, one of $x,y$ is nonpositive and no $\lambda\in\mathbb C_+$ satisfies \eqref{eq:fracrhp}. The region covered by these choices is therefore
\begin{equation}
\Omega_z=\mathbb C\setminus\bigl(({-\infty},0]\cup[1-z,+\infty)\bigr).
\end{equation}
At each $x\in\Omega_z$, the strict inequalities in \eqref{eq:fracrhp} allow us to keep $\lambda$ fixed throughout a neighborhood of $x$. Since $\mathcal S_z(x;\lambda)$ is analytic in $x$ there, the continuation \eqref{eq:contS} is analytic throughout the region $\Omega_z$ shown in Fig.~\ref{fig:pana}.

The excluded region is
\begin{equation}
\mathbb C\setminus \Omega_z = (-\infty,0]\cup[1-z,+\infty),  
\end{equation}
and we take these two excluded rays as branch cuts.
In particular, the two finite branch points, $x=0$ and $x=1-z$, correspond to the soft limits $k_1=0$ and $k_2=0$, respectively. The other branch point at infinity, on the other hand, is related to both the total energy singularity and the third soft limit, as $k_T/k_1=1/x$ and $k_3/k_1=z/x$ approach zero simultaneously with $k_3/k_T=z$ fixed. We will study the asymptotic (singular) behaviors towards these branch points below.

\subsection{Soft limit and the cosmological collider signal}
\label{sec:softbp}

For fixed $0<z<1/2$, the crossing symmetry $\mathcal S_z(x)=\mathcal S_z(y)$ relates the two finite branch points in Fig.~\ref{fig:pana}. Therefore, we focus on the branch point at $x\to 0$, and we approach it along a fixed direction $x=|x|e^{\ii\phi}$ with $|\phi| <\pi$, so $y=1-z-x\to1-z$. To characterize the singularity at the branch point, we compute the nonanalytic part of $\mathcal S_z(x)$ that contributes to the discontinuity along the branch cut \cite{Liu:2024xyi}, which also corresponds to the oscillatory CC signal \cite{Qin:2023bjk,Qin:2023nhv}. As we will see, such nonanalyticity comes from a specific soft region of the radial spectral integral.

To evaluate $\mathcal S_z(x)$ along this ray, we choose a common phase $\lambda$ that puts both $\lambda x$ and $\lambda y$ in $\mathbb C_+$. Taking $\lambda=e^{-\ii\phi/2}$ in \eqref{eq:Slam} gives $\operatorname{Re}(\lambda x)=|x|\cos(\phi/2)$ and $\operatorname{Re}(\lambda y)=(1-z-|x|)\cos(\phi/2)$, both positive for $0<|x|<1-z$ and $|\phi|<\pi$.
In this region, the integral gives the analytic continuation $\mathcal S_z(x)=\mathcal S_z(x;\lambda)$ by \eqref{eq:contS}.

We use the method of regions~\cite{Beneke:1997zp} to separate the hard and soft spectral contributions in \eqref{eq:Slam}. At fixed $z$, $|x|$ is the only soft kinematic scale, so we hold each hard $p_i$ fixed and write each soft parameter as $p_i=|x|\hat p_i$ with fixed $\hat p_i$. When all three $p_i$ are hard, Bessel completeness gives the limit of the vertex function \eqref{eq:VtoF},
\begin{equation}
V_\mu(\lambda x;p_2,p_3)
=\int_0^\infty\dd r\,r\,e^{-\lambda xr}J_\mu(p_2r)J_\mu(p_3r)\xrightarrow[]{x\to0}\frac{\delta(p_2-p_3)}{p_2}.
\label{eq:Vlimit}
\end{equation}
In \eqref{eq:Slam}, the delta function sets $p_3=p_2$ in the remaining factors and leaves the weight $1/p_2$. Evaluating the remaining factors at $x=0$ and $y=1-z$ gives the leading hard contribution
\begin{align}
\mathcal S_z^{\mathrm{hard}}(x)
&\sim-\frac{\lambda^3 x(1-z)z}{8}
\sum_{\mu=\pm\ii\nt}\int_0^\infty\dd p_1\int_0^\infty\frac{\dd p_2}{p_2}\,
\cA(0,\lambda(1-z),\lambda z;p_1,p_2,p_2)\nonumber\\
&\qquad\times V_\mu(\lambda(1-z);p_1,p_2)V_\mu(\lambda z;p_1,p_2).
\label{eq:background}
\end{align}
We note that the double integral above scales as $\lambda^{-3}$ which cancels the prefactor $\lambda^3$, so \eqref{eq:background} is independent of $\lambda$ and gives an analytic background proportional to $x$. For higher order corrections, expanding the exponential in \eqref{eq:Vlimit} and the remaining $x$-dependent factors under the spectral integral gives a Taylor expansion in integer powers of $x$. The nonanalytic contribution therefore must come from a soft spectral region, where at least one of the $p_i$ is soft and of order $|x|$. We will show that the only nontrivial soft region has $p_1$ hard and both $p_2,p_3$ soft, which gives a nonanalytic contribution proportional to $x^{2\pm2\ii\nt}$.

We first consider the region where $p_1$ is soft and set $p_1=|x|\hat p_1$, with $p_2$ and $p_3$ each either hard or soft. By \eqref{eq:tri3d}, the leading dependence of the triangle kernel on $\hat p_1$ is
\begin{equation}
\cA(\lambda x,\lambda y,\lambda z;|x|\hat p_1,p_2,p_3)
=|x|\hat p_1p_2p_3\,I_\Delta|_{p_1=|x|\hat p_1}
\sim |x|\hat p_1p_2p_3\,I_\Delta|_{p_1=0},
\end{equation}
where $I_\Delta$ can be computed by the Feynman integral \eqref{eq:trifp} continued to the external momenta $(\lambda x,\lambda y,\lambda z)$.
Meanwhile, the two vertex functions that depend on $p_1$ become
\begin{align}
&V_\mu(\lambda y;|x|\hat p_1,p_3)\sim
\frac{2\Gamma(\mu+\frac32)}{\sqrt{\pi}\,\Gamma(1+\mu)}
\frac{\lambda y\,(|x|\hat p_1p_3)^\mu}{[(\lambda y)^2+p_3^2]^{\mu+3/2}},\\
&V_\mu(\lambda z;|x|\hat p_1,p_2)\sim
\frac{2\Gamma(\mu+\frac32)}{\sqrt{\pi}\,\Gamma(1+\mu)}
\frac{\lambda z\,(|x|\hat p_1p_2)^\mu}{[(\lambda z)^2+p_2^2]^{\mu+3/2}}.
\end{align}
The leading term is then proportional to the scaleless integral $\int_0^\infty\!\dd\hat p_1\,\hat p_1^{1+2\mu}$, and thus vanishes. Expanding \eqref{eq:VtoF} and \eqref{eq:area} to higher orders adds only integer powers of $\hat p_1$. The resulting integrals of the form $\int_0^\infty\!\dd\hat p_1\,\hat p_1^{1+2\mu+n}$, with $n=1,2,\ldots$, are scaleless as well.

For hard $p_1$, a single soft parameter $p_i$ with $i=2$ or $3$ gives an integral of the same form, $\int_0^\infty\!\dd\hat p_i\,\hat p_i^{1+2\mu+n}$ with $n=0,1,\ldots$. These contributions also vanish because the integrals are scaleless. The only nontrivial soft region therefore has $p_1$ hard and both $p_2,p_3$ of order $|x|$.

In this double soft region, we set $p_2=|x|\hat p_2$ and $p_3=|x|\hat p_3$. This leaves $\chi_1$ in \eqref{eq:chis} fixed and makes $\chi_2,\chi_3$ grow as $|x|^{-1}$. To expand $\cA$, we use the Feynman parameter representation
\eqref{eq:trifp} of $I_\Delta$, where $\xi_i$ multiplies the
propagator denominator containing $p_i^2$. The delta function fixes $\xi_3=1-\xi_1-\xi_2$.
At fixed $0<\xi_2<1$, the leading contribution comes from the region near $\xi_1=0$ where $\xi_1$ is of order $|x|^2$. Integrating over $\xi_1$ in this region and using $(\lambda x)^2=|x|^2/\lambda^2$, we obtain
\begin{equation}
\cA\sim\frac{|x| p_1\hat p_2\hat p_3}{8\pi}
\int_0^1\frac{\dd\xi_2}
{\bigl[p_1^2+\lambda^2\bigl((1-\xi_2)y^2+\xi_2 z^2\bigr)\bigr]
\sqrt{\xi_2\hat p_2^2+(1-\xi_2)\hat p_3^2+\lambda^{-2}\xi_2(1-\xi_2)}}.
\label{eq:epker}
\end{equation}
The square root is on the principal branch. For the three vertex functions, we have
\begin{align}
V_\mu(\lambda x;|x|\hat p_2,|x|\hat p_3)
&=|x|^{-2}V_\mu(\lambda^{-1};\hat p_2,\hat p_3),\\
V_\mu(\lambda y;p_1,|x|\hat p_3)
&\sim
\frac{2\Gamma(\mu+\frac32)}{\sqrt{\pi}\,\Gamma(1+\mu)}
\frac{\lambda y\,(|x|p_1\hat p_3)^\mu}{[p_1^2+(\lambda y)^2]^{\mu+3/2}},\\
V_\mu(\lambda z;p_1,|x|\hat p_2)
&\sim
\frac{2\Gamma(\mu+\frac32)}{\sqrt{\pi}\,\Gamma(1+\mu)}
\frac{\lambda z\,(|x|p_1\hat p_2)^\mu}{[p_1^2+(\lambda z)^2]^{\mu+3/2}},
\label{eq:evz}
\end{align}
where each complex power is taken on its principal branch and we set $y=1-z$ at leading order.
Substituting \eqref{eq:epker}--\eqref{eq:evz} into \eqref{eq:Slam} gives the leading nonanalytic contribution from this double soft region
\begin{equation}
\mathcal S_z^{\mathrm{soft}}(x)
\sim C_{\ii\nt}(z)\,x^{2+2\ii\nt}
+C_{-\ii\nt}(z)\,x^{2-2\ii\nt}.
\label{eq:ess}
\end{equation}
Using $|x|=\lambda^2 x$, we obtain the coefficient $C_\mu(z)$
\begin{align}
C_\mu(z)
&=-\frac{\lambda^{7+4\mu} z^2(1-z)^2\,\Gamma(\mu+\frac32)^2}{16\pi^2\,\Gamma(1+\mu)^2}
\int_0^\infty\!\frac{\dd p_1\,p_1^{1+2\mu}}
{[p_1^2+\lambda^2(1-z)^2]^{\mu+3/2}\,[p_1^2+\lambda^2 z^2]^{\mu+3/2}}\nonumber\\
&\quad\times\int_0^1\!\frac{\dd\xi_2}
{p_1^2+\lambda^2[(1-\xi_2)(1-z)^2+\xi_2 z^2]}\nonumber\\
&\quad\times\int_0^\infty\!\dd\hat p_2\int_0^\infty\!\dd\hat p_3\,
\frac{(\hat p_2\hat p_3)^{1+\mu}V_\mu(\lambda^{-1};\hat p_2,\hat p_3)}
{\sqrt{\xi_2\hat p_2^2+(1-\xi_2)\hat p_3^2+\lambda^{-2}\xi_2(1-\xi_2)}}.
\label{eq:eci}
\end{align}
Again $C_\mu(z)$ is independent of $\lambda$. For real $z$, the coefficients $C_{\ii\nt}(z)$ and $C_{-\ii\nt}(z)$ are complex conjugates. The two terms in \eqref{eq:ess} therefore give the leading CC signal
\begin{equation}
\mathcal S_{z}^{\mathrm{sig}}(x)
=\mathcal S_z^{\mathrm{soft}}(x)
\sim
2|C_{\ii\nt}(z)|\,x^2
\cos\!\left[2\nt\log x+\arg C_{\ii\nt}(z)\right],\qquad x\to 0,
\end{equation}
where $\log x$ is the principal logarithm. On the positive real axis the oscillation frequency in $\log x$ is $\omega=2\nt$.

Furthermore, we can compute $C_\mu(z)$ analytically. We first introduce a real Schwinger parameter $\alpha$ for the inverse square root in \eqref{eq:eci},
\begin{align}
\frac{1}{\sqrt{\xi_2\hat p_2^2+(1-\xi_2)\hat p_3^2+\lambda^{-2}\xi_2(1-\xi_2)}}
&=\sqrt{\frac{\lambda}{\pi}}\int_0^\infty\frac{\dd\alpha}{\sqrt{\alpha}}\,
e^{-\lambda\alpha[\xi_2\hat p_2^2+(1-\xi_2)\hat p_3^2]-\alpha\xi_2(1-\xi_2)/\lambda}.
\end{align}
Then, using the radial representation \eqref{eq:VtoF} of the soft vertex function, we obtain
\begin{align}
&\int_0^\infty\!\dd\hat p_2\int_0^\infty\!\dd\hat p_3\,
\frac{(\hat p_2\hat p_3)^{1+\mu}V_\mu(\lambda^{-1};\hat p_2,\hat p_3)}
{\sqrt{\xi_2\hat p_2^2+(1-\xi_2)\hat p_3^2+\lambda^{-2}\xi_2(1-\xi_2)}}\nonumber\\
=&~\sqrt{\frac{\lambda}{\pi}}\int_0^\infty\dd r\,r\,e^{-r/\lambda}
\int_0^\infty\frac{\dd\alpha}{\sqrt{\alpha}}\,e^{-\alpha\xi_2(1-\xi_2)/\lambda}\nonumber\\
&\quad\times\int_0^\infty\!\dd\hat p_2\,\hat p_2^{1+\mu}
e^{-\lambda\alpha\xi_2\hat p_2^2}J_\mu(\hat p_2r)
\;\int_0^\infty\!\dd\hat p_3\,\hat p_3^{1+\mu}
e^{-\lambda\alpha(1-\xi_2)\hat p_3^2}J_\mu(\hat p_3r)\nonumber\\
=&~\frac{\lambda^{-2\mu-3/2}}{2^{2+2\mu}\sqrt{\pi}\,[\xi_2(1-\xi_2)]^{1+\mu}}
\int_0^\infty\dd r\,r^{1+2\mu}e^{-r/\lambda}
\int_0^\infty\frac{\dd\alpha}{\alpha^{5/2+2\mu}}\,
e^{-\alpha\xi_2(1-\xi_2)/\lambda-r^2/[4\lambda\alpha\xi_2(1-\xi_2)]}\nonumber\\
=&~\sqrt{\frac{2}{\pi}}\,\frac{[\xi_2(1-\xi_2)]^{\mu+1/2}}{\lambda^{2\mu+3/2}}
\int_0^\infty\dd r\,r^{-1/2}e^{-r/\lambda}K_{2\mu+3/2}(r/\lambda)\nonumber\\
=&~\frac{\pi\,\lambda^{-1-2\mu}}{\sin(2\pi\mu)}\,[\xi_2(1-\xi_2)]^{\mu+1/2}.
\label{eq:esm}
\end{align}
In the second equality, we evaluate the Gaussian Bessel integrals over $\hat p_2$ and $\hat p_3$. The $\alpha$ integral then gives the modified Bessel function in the third equality. The last integral is evaluated for $-1<\operatorname{Re}\mu<-1/2$ and then analytically continued to $\mu=\pm\ii\nt$.
Substituting \eqref{eq:esm} into \eqref{eq:eci} and carrying out the $\xi_2$ integral gives
\begin{align}
C_\mu(z)
&=-\frac{\lambda^{6+2\mu} z^2(1-z)^2\,\Gamma(\mu+\frac32)^2}
{16\pi\,\Gamma(1+\mu)^2\sin(2\pi\mu)}
\int_0^\infty\!\dd p_1\,
\frac{p_1^{1+2\mu}}
{[p_1^2+\lambda^2(1-z)^2]^{\mu+3/2}\,[p_1^2+\lambda^2 z^2]^{\mu+3/2}}\nonumber\\
&\qquad\times\int_0^1\!\dd\xi_2\,
\frac{[\xi_2(1-\xi_2)]^{\mu+1/2}}{p_1^2+\lambda^2[(1-\xi_2)(1-z)^2+\xi_2 z^2]}\nonumber\\
&=-\frac{2^{2\mu-2}\lambda^{6+2\mu} z^2(1-z)^2\,\Gamma(\mu+\frac32)^4}
{\pi\,\Gamma(1+\mu)^2\Gamma(2\mu+3)\sin(2\pi\mu)}\nonumber\\
&\qquad\times\int_0^\infty\!
\frac{\dd p_1\,p_1^{1+2\mu}}
{[p_1^2+\lambda^2(1-z)^2]\,[p_1^2+\lambda^2 z^2]\,
\bigl[2p_1^2+\lambda^2((1-z)^2+z^2)\bigr]^{2\mu+2}}\nonumber\\
&\qquad\times{}_2F_1\!\left[\begin{matrix}\mu+\tfrac32,\mu+1\\\mu+2\end{matrix}\middle|
\frac{\lambda^4(1-2z)^2}{\bigl[2p_1^2+\lambda^2((1-z)^2+z^2)\bigr]^2}\right].
\label{eq:ecp1}
\end{align}
To perform the remaining $p_1$ integral, we notice that the hypergeometric argument in \eqref{eq:ecp1} tends uniformly to zero in $p_1$ as $z\to1/2$. We can thus expand in this argument near $z=1/2$ and evaluate the $p_1$ integrals term by term to obtain
\begin{align}
C_\mu(z)
&=-\frac{2^{2\mu}\lambda^{6+2\mu} z^2(1-z)^2\,\Gamma(\mu+\frac32)^4}
{\pi\,\Gamma(1+\mu)^2\Gamma(2\mu+3)\sin(2\pi\mu)}
\sum_{n=0}^\infty\lambda^{4n}(1-2z)^{2n}
\sum_{j=0}^{n}\frac{(\mu+\frac32)_j(\mu+1)_j}{(\mu+2)_j\,j!}\nonumber\\
&\quad\times\int_0^\infty\!
\frac{\dd p_1\,p_1^{1+2\mu}}{\bigl[2p_1^2+\lambda^2((1-z)^2+z^2)\bigr]^{2\mu+4+2n}}\nonumber\\
&=\frac{2^{\mu+3}z^2(1-z)^2}{\bigl[(1-z)^2+z^2\bigr]^{\mu+3}}\,
\frac{\Gamma(\mu+\frac32)^4\Gamma(\mu+3)\Gamma(-2-2\mu)}
{32\pi^2\Gamma(1+\mu)\Gamma(4+2\mu)}
\nonumber\\
&\quad\times
\sum_{n=0}^\infty
\frac{(\mu+3)_{2n}}{(2\mu+4)_{2n}}
\left[\frac{1-2z}{(1-z)^2+z^2}\right]^{2n}
\sum_{j=0}^{n}\frac{(\mu+\frac32)_j(\mu+1)_j}{(\mu+2)_j\,j!}.
\label{eq:ecoe}
\end{align}
In the $n$-th term the beta integral is proportional to $[\lambda^2((1-z)^2+z^2)]^{-\mu-3-2n}$, which cancels the explicit power $\lambda^{6+2\mu+4n}$ as expected. The final series converges for any $0<z<1/2$ since $|1-2z|<(1-z)^2+z^2$.

In particular, the physical squeezed limit $x\to0^+$ has $y,z\to1/2$, where only the $n=0$ term of \eqref{eq:ecoe} survives at $z=1/2$, giving the leading squeezed coefficient
\begin{equation}
C_\mu(1/2)=
\frac{2^{2+2\mu}\,\Gamma(\frac32+\mu)^4\Gamma(3+\mu)\Gamma(-2-2\mu)}
{32\pi^2\Gamma(1+\mu)\Gamma(4+2\mu)}.
\label{eq:eeh}
\end{equation}
This reproduces exactly the same result in \cite{Qin:2026yuo} under the normalization \eqref{eq:shape}.

\subsection{Infinity and the total energy singularity}

To take the limit $x\to\infty$ in the complex plane, we parameterize two conjugate rays by
\begin{equation}
x=\frac{1-z}{2}\pm\ii L e^{\pm\ii\phi},\qquad
y=1-z-x=\frac{1-z}{2}\mp\ii L e^{\pm\ii\phi},\qquad L\to+\infty,
\end{equation}
where we hold $z\in(0,1/2)$, $\nt>0$, and $|\phi|<\pi/2$ fixed. Both rays start at $x=y=(1-z)/2$, the midpoint of the physical interval in Fig.~\ref{fig:pana}. The parameter $L=|x-(1-z)/2|$ measures the distance from this point to $x$. The upper sign selects a ray in the upper half-plane, with $\phi$ measuring its angle from the positive imaginary axis. The lower sign gives its reflection across the real axis.

We use the integral representation \eqref{eq:Slam} to determine the leading behavior of $\mathcal S_z(x)$ as $L\to\infty$. To keep both $\lambda x$ and $\lambda y$ in $\mathbb C_+$ so that the integral representation is valid, we take $\lambda=e^{-\ii\phi}$ on the upper ray and $\lambda=e^{+\ii\phi}$ on its reflection. Since $\mathcal S_z(x^*)=\mathcal S_z^*(x)$ by \eqref{eq:Slam}, it suffices to evaluate the integral on the upper ray, where
\begin{equation}
\lambda x=\frac{1-z}{2}e^{-\ii\phi}+\ii L,\qquad \lambda y=\frac{1-z}{2}e^{-\ii\phi}-\ii L,
\label{eq:infrota}
\end{equation}
so both real parts equal $\tfrac{1-z}{2}\cos\phi>0$. By \eqref{eq:contS}, $\mathcal S_z(x)=\mathcal S_z(x;\lambda)$ along the entire ray.

To identify the spectral regions that may contribute at leading order for large $L$, we notice that at fixed $p,p'>0$, the vertex function in \eqref{eq:VtoF} diverges as $k^2\to-(p\pm p')^2$, where its hypergeometric argument approaches $1$. Keeping the leading term in the expansion of $\Ft$ at unity~\cite{DLMF}, we obtain
\begin{equation}
V_\mu(k;p,p')\sim
\frac{k\,\chi^{1/2-\mu}}{\pi(pp')^{3/2}(\chi^2-1)},
\qquad \chi \equiv \frac{k^2+p^2+p'^2}{2pp'}\to\pm1,
\end{equation}
where the power of $\chi$ is taken on the principal branch. We therefore examine the regions in which all three $\chi^2_i$ given by \eqref{eq:chis} approach $1$ together.

For the vertex function $V_\mu(\lambda z;p_1,p_2)$, only $\chi_3\to +1$ is possible, which requires $p_{1,2}\to\infty$ with $p_1/p_2\to 1$, and thus we have
\begin{equation}
V_\mu(\lambda z;p_1,p_2)
\sim\frac{\lambda z}{\pi\sqrt{p_1p_2}\bigl[(p_1-p_2)^2+(\lambda z)^2\bigr]},
\end{equation}
which also implies that the leading contribution comes from the region where $|p_1-p_2| = O(1) \ll p_{1,2}$. Then the other two vertex functions $V_\mu(\lambda y;p_1,p_3)$ and $V_\mu(\lambda x;p_2,p_3)$ can have either $\chi_{1,2}\to +1$ when $|p_{1,2}-p_3| \to L$, or $\chi_{1,2}\to -1$ when $p_{1,2}+p_3 \to L$.

For these two possibilities, we define
\begin{equation}
(u,v)=
\begin{cases}
\bigl(|p_1-p_3|-L,\,|p_2-p_3|-L\bigr), & (\chi_1,\chi_2,\chi_3)\to(+1,+1,+1),\\
\bigl(p_1+p_3-L,\,p_2+p_3-L\bigr), & (\chi_1,\chi_2,\chi_3)\to(-1,-1,+1),
\end{cases}
\label{eq:infwoff}
\end{equation}
with $u,v=O(1)$ in the dominant region. Notice that we must have $p_{1,2}>p_3$ or $p_{1,2}<p_3$ in the first case; otherwise we would have $|p_1-p_2| = 2L+u+v \gg O(1)$. In both cases, substituting \eqref{eq:infrota} and \eqref{eq:infwoff} gives the same leading product,
\begin{align}
&V_\mu(\lambda x;p_2,p_3)\,V_\mu(\lambda y;p_1,p_3)\,V_\mu(\lambda z;p_1,p_2)\nonumber\\
&\quad\sim\frac{\lambda z}{\pi^3p_1p_2p_3}\,
 \frac{1}{
          \bigl[\lambda(1-z)+2\ii u\bigr]\bigl[\lambda(1-z)-2\ii v\bigr]
          \bigl[(\lambda z)^2+(u-v)^2\bigr]}.
\label{eq:infvp}
\end{align}
To compare the two regions in the spectral integral, we use $u,v,p_3$ as integration variables. By \eqref{eq:tri3d}, the common factor $1/(p_1p_2p_3)$ in
\eqref{eq:infvp} combines with $\cA$ to give $I_\Delta$.
The integral representation \eqref{eq:kernelf} then gives
\begin{equation}
I_\Delta=
\frac{\int_0^\infty\frac{\dd t}{w+\cosh t}}
{4\pi\sqrt{(\lambda x)^2+(p_2+p_3)^2}\,
 \sqrt{(\lambda y)^2+(p_1+p_3)^2}\,
 \sqrt{(\lambda z)^2+(p_1+p_2)^2}},
\label{eq:inffk}
\end{equation}
with $w$ given by \eqref{eq:area}. When $\chi_{1,2}\to +1$ in \eqref{eq:infwoff}, we have $p_1=p_3\pm(L+u)$ and $p_2=p_3\pm(L+v)$. Using $(p_i+p_j)^2=(p_i-p_j)^2+4p_ip_j$ in \eqref{eq:inffk} gives
\begin{equation}
  \begin{cases}
  \sqrt{(\lambda x)^2+(p_2+p_3)^2}\sim 2\sqrt{p_2p_3},\\
  \sqrt{(\lambda y)^2+(p_1+p_3)^2}\sim 2\sqrt{p_1p_3},\\
  \sqrt{(\lambda z)^2+(p_1+p_2)^2}\sim 2\sqrt{p_1p_2},\\
  w\to 1,
  \end{cases}
\end{equation}
so that
\begin{align}
I_\Delta &\sim
\frac{1}
 {4\pi\,(2\sqrt{p_2p_3})(2\sqrt{p_1p_3})(2\sqrt{p_1p_2})}
\int_0^\infty\frac{\dd t}{1+\cosh t}
=\frac{1}{32\pi p_1p_2p_3}\nonumber\\
&=\frac{1}{32\pi p_3\,[p_3\pm(L+u)]\,[p_3\pm(L+v)]}
\sim\frac{1}{32\pi p_3(p_3\pm L)^2},
\label{eq:infcosk}
\end{align}
where the $\pm$ sign corresponds to either $p_{1,2}>p_3$ or $p_{1,2}<p_3$.
On the other hand, when $\chi_{1,2}\to -1$ in \eqref{eq:infwoff}, we have $p_1=L-p_3+u$ and $p_2=L-p_3+v$. Substituting these expressions gives
\begin{equation}
  \begin{cases}
  \sqrt{(\lambda x)^2+(p_2+p_3)^2}\sim \sqrt{L}\,\sqrt{2v+\ii\lambda(1-z)},\\
  \sqrt{(\lambda y)^2+(p_1+p_3)^2}\sim \sqrt{L}\,\sqrt{2u-\ii\lambda(1-z)},\\
  \sqrt{(\lambda z)^2+(p_1+p_2)^2}\sim 2\sqrt{p_1p_2},\\
  w\to \dfrac{u+v}{\sqrt{2u-\ii\lambda(1-z)}\,\sqrt{2v+\ii\lambda(1-z)}},
  \end{cases}
\end{equation}
and thus
\begin{align}
I_\Delta &\sim \frac{1}{8\pi L\sqrt{p_1p_2}}
\int_0^\infty\!
\frac{\dd t}{u+v+\sqrt{2u-\ii\lambda(1-z)}\,\sqrt{2v+\ii\lambda(1-z)}\cosh t}
\nonumber\\
&=\frac{1}{16\pi L\sqrt{(L-p_3+u)(L-p_3+v)}}\,
\frac{\log\bigl[2u-\ii\lambda(1-z)\bigr]-\log\bigl[2v+\ii\lambda(1-z)\bigr]}
{u-v-\ii\lambda(1-z)}\nonumber\\
&\sim\frac{1}{16\pi L(L-p_3)}\,
\frac{\log\bigl[2u-\ii\lambda(1-z)\bigr]-\log\bigl[2v+\ii\lambda(1-z)\bigr]}
{u-v-\ii\lambda(1-z)},
\label{eq:infsinki}
\end{align}
where the last line uses $L-p_3 = p_1-u = p_2-v \gg u,v$.

Now we can compare the two contributions from \eqref{eq:infcosk} and \eqref{eq:infsinki} by considering the integral over $p_3$ in the two regions with fixed $u,v = O(1)$.
For the $+$ sign in \eqref{eq:infcosk}, including the factor $-\lambda^3 xyz/8 \propto L^2$ in \eqref{eq:Slam}, the dominant contribution comes from
\begin{equation}
L^2\int_\Lambda^L\frac{\dd p_3}{p_3(p_3 + L)^2}
\sim \log L,
\end{equation}
with a constant $\Lambda \gg 1$, while if we take the $-$ sign, the dominant contribution comes from
\begin{equation}
L^2\int_{L+\Lambda}^\infty \frac{\dd p_3}{p_3(p_3 - L)^2}
\sim\frac{L}{\Lambda}.
\end{equation}
For \eqref{eq:infsinki}, on the other hand, the integral is dominated by
\begin{equation}
  L^2\int_{\Lambda}^{L-\Lambda}\frac{\dd p_3}{L(L-p_3)}
  =L\log\frac{L-\Lambda}{\Lambda}\sim L\log L.
  \label{eq:LlogL}
\end{equation}
Therefore, the leading contribution proportional to $L\log L$ in the limit $L\to\infty$ comes from the region where $\chi_{1,2}\to -1$ and $\chi_3\to +1$. More explicitly, we can determine the coefficient by performing the remaining integrals over $u$ and $v$. Combining \eqref{eq:infvp}, \eqref{eq:infsinki} and \eqref{eq:LlogL} in \eqref{eq:Slam} and summing the two equal leading terms for $\mu=\pm\ii\nt$, we obtain
\begin{align}
\mathcal S_z\left(\frac{1-z}{2}+\ii L e^{\ii\phi}\right)
&\sim -\frac{(\lambda z)^2}{64\pi^4} L\log L
 \int_{-\infty}^{+\infty}
 \frac{\dd u\dd v}{(\lambda z)^2+(u-v)^2}
 \nonumber\\
&\quad\times
 \frac{\log[2u-\ii\lambda(1-z)]-\log[2v+\ii\lambda(1-z)]}
 {[u-v-\ii\lambda(1-z)]
 [\lambda(1-z)+2\ii u][\lambda(1-z)-2\ii v]}
 \nonumber\\
&= -\frac{\lambda z L\log L}{64\pi^3}
 \int_{-\infty}^{+\infty}\!\dd v\,
 \frac{\log[2v-\ii\lambda(1+z)]-\log[2v+\ii\lambda(1-z)]}
 {(-\ii\lambda)[2v-\ii\lambda(1+z)][2v+\ii\lambda(1-z)]}
 \nonumber\\
&=-\frac{z}{128\pi\lambda}\,L\log L .
\end{align}
We evaluated the $u$ integral by closing the contour in the lower half-plane, where the only pole is at $u=v-\ii\lambda z$. The remaining $v$ integrand is $1/(8\lambda^2)$ times the derivative of the squared difference of logarithms. The logarithm difference tends to $-2\pi\ii$ as $v\to-\infty$ and to zero as $v\to+\infty$.

We can now express this asymptotic behavior in terms of $x$. On the upper ray, $L/\lambda =-\ii[x-(1-z)/2]$, so
\begin{equation}
  \frac{L\log L}{\lambda} = -\ii x\log x + O(|x|),\qquad x\to \infty.
\end{equation}
Using $\mathcal S_z(x^*)=\mathcal S_z^*(x)$ on the lower ray then gives
\begin{equation}
\mathcal S_z(x) \sim
\begin{cases}
\displaystyle +\frac{\ii z x}{128\pi}\log x, & \operatorname{Im}x>0,\\[5pt]
\displaystyle -\frac{\ii z x}{128\pi}\log x, & \operatorname{Im}x<0,
\end{cases}
\qquad x\to\infty,
\label{eq:infasy}
\end{equation}
along any fixed ray inside either half-plane, with both logarithms on the principal branch. Unlike the soft limits, this asymptotic behavior is independent of the internal mass parameter $\nt$, which is consistent with the fact that the total energy singularity originates from the past infinity, where all massive fields are effectively massless in the BD vacuum.

\subsection{Dispersion integral}
Having determined the analytic structure of $\mathcal S_z(x)$, we are now in a position to reconstruct the full shape function from its discontinuities across the two branch cuts by means of a dispersion integral~\cite{Liu:2024xyi}. The asymptotic behavior at the three branch points suggests a particularly simple subtraction scheme. As we have shown in Sec.~\ref{sec:softbp}, $\mathcal S_z(x)$ vanishes linearly in both soft limits, $x\to0$ and $y\to0$, while it grows as $x\log x$ at infinity according to \eqref{eq:infasy}. It is therefore natural to make one subtraction at each soft branch point, so that $\mathcal S_z(x)/(xy)$ remains bounded at both soft points and vanishes at infinity. Applying Cauchy's integral formula to this function and deforming the contour onto the two cuts, we obtain
\begin{equation}
\mathcal S_z(x)=\frac{x(1-z-x)}{2\pi\ii}
\left(\int_{-\infty}^{0}+\int_{1-z}^{\infty}\right)\!\dd s\,
\frac{\operatorname{Disc}\mathcal S_z(s)}{s(1-z-s)(s-x)},
\qquad x\in\Omega_z,
\label{eq:fradis}
\end{equation}
where $\operatorname{Disc}\mathcal S_z(s)\equiv\mathcal S_z(s+\ii0)-\mathcal S_z(s-\ii0)$.
The map $s\to1-z-s$ takes the upper edge of one cut to the lower edge of the other. Crossing symmetry $\mathcal S_z(x)=\mathcal S_z(y)$ therefore implies $\operatorname{Disc}\mathcal S_z(1-z-s)=-\operatorname{Disc}\mathcal S_z(s)$. When we change variables on the left cut in \eqref{eq:fradis}, this minus sign cancels against the one from $1-z-s-x=-(s-y)$. We thus recover the single integral over the right cut given in \eqref{eq:intro-dispersion},
\begin{equation}
\mathcal S_z(x)=\frac{xy}{2\pi\ii}
\int_{1-z}^{\infty}\!\dd s\,
\frac{\operatorname{Disc}\mathcal S_z(s)}{s(1-z-s)}
\left(\frac{1}{s-x}+\frac{1}{s-y}\right).
\end{equation}

\section{Mass dependence of the triangle}
\label{sec:analytic}

We now fix the external momenta and use the radial spectral representation \eqref{eq:hyp} to study the dependence on the mass of the scalar in the loop. The mass enters only through the common Bessel order $\mu$ of the three vertex functions. We first continue the representation from the principal series to the complementary series, and then evaluate it at various special values of the mass, including the case of a conformally coupled scalar, the massless limit, and the heavy mass limit.

\subsection{Continuation to the complementary series}
\label{sec:sing}

In the principal series, $B=\cT_{\ii\nt}+\cT_{-\ii\nt}$ with $\nt=\sqrt{m^2-9/4}$. In the complementary series, $\nt=-\ii\nu$ with $\nu=\sqrt{9/4-m^2}$, so the two orders become $\mu=\pm\nu$. To determine when \eqref{eq:hyp} gives these contributions directly, we examine its endpoints at fixed physical momenta $k_i>0$.

We first consider the upper endpoints with all three spectral parameters bounded away from zero. If only $p_\ell$ grows, $p_\ell^2 I_\Delta$ tends to a finite bubble integral by \eqref{eq:tri3d}, so $\cA=p_1p_2p_3 I_\Delta$ scales as $p_\ell^{-1}$. Each of the two vertex functions containing $p_\ell$ scales as $p_\ell^{-3-\mu}$ by \eqref{eq:VtoF}. Thus, for generic $\mu$,
\begin{equation}
\cA\,V_\mu(k_1;p_2,p_3)\,V_\mu(k_2;p_1,p_3)\,V_\mu(k_3;p_1,p_2)
\propto p_\ell^{-7-2\mu},\qquad p_\ell\to\infty,
\label{eq:endpoints}
\end{equation}
so the integral converges at infinity for every positive mass. It also converges when two or all three spectral parameters tend to infinity together.\footnote{The kernel $\cA$ stays bounded by \eqref{eq:area}. When the largest and smallest $p_i$ are widely separated, two vertex functions are each $O((pp')^{-3/2})$ by \eqref{eq:VtoF}, giving an integrable power for every large parameter. When all three parameters are comparable and large, take $P=p_3$ as their common scale. Each vertex function is then $O\bigl(1/\{P[k^2+(p-p')^2]\}\bigr)$. Integrating over the two independent differences leaves a tail bounded by a constant times $\int^\infty\dd P/P^3$.}

On the other hand, for generic $\mu$ the small $p$ expansion of \eqref{eq:VtoF} gives
\begin{equation}
V_\mu(k;p,p')\sim
\frac{2\Gamma(\mu+\tfrac32)}{\sqrt{\pi}\,\Gamma(1+\mu)}
\frac{k(pp')^\mu}{(k^2+p'^2)^{\mu+3/2}},\qquad p\to0 .
\label{eq:vertex-small-pair}
\end{equation}
This expansion is uniform in $p'>0$, so for $p_\ell\to 0$, the two adjacent vertex functions give $p_\ell^{2\mu}$. Since $\cA=p_1p_2p_3 I_\Delta$ and $I_\Delta$ remains finite as $p_\ell\to0$, the integrand of $\cT_\mu$ scales as $p_\ell^{1+2\mu}$, so $\cT_\mu$ is integrable at zero for $\operatorname{Re}\mu>-1$. Therefore, in the complementary series, \eqref{eq:hyp} gives $\cT_\nu$ directly for $0<\nu<3/2$ and $\cT_{-\nu}$ for $0<\nu<1$.

To continue $\cT_{-\nu}$ to $1\le\nu<3/2$ ($0<m\le\sqrt{5}/2$), we subtract the leading term $\propto p_\ell^{1+2\mu}$ of the integrand at each lower endpoint. This subtraction is sufficient since the remainder scales as $p_\ell^{2+2\mu}$ and is integrable for any $\mu=-\nu\in(-3/2,0)$. For instance, if we write the integrand as $p_\ell^{1-2\nu}f(p_\ell)$ with $f(p_\ell)=f(0)+O(p_\ell)$ as $p_\ell\to 0$, then we can subtract $f(0)e^{-p_\ell/\Lambda}$ from $f(p_\ell)$ and add back its endpoint contribution analytically,
\begin{align}
\int_0^\infty\dd p_\ell\,p_\ell^{1-2\nu} f(p_\ell)
={}&\int_0^\infty\dd p_\ell\,p_\ell^{1-2\nu}
\bigl[f(p_\ell)-f(0)e^{-p_\ell/\Lambda}\bigr]
+\Lambda^{2-2\nu}\Gamma(2-2\nu)f(0),
\label{eq:fp}
\end{align}
where $\Lambda>0$ is an arbitrary scale. 

One may notice a pole at $\nu=1$ from the factor $\Gamma(2-2\nu)$ in the second term of \eqref{eq:fp}. However, according to \eqref{eq:vertex-small-pair}, the coefficient of $(pp')^{-\nu}$ in the small $p$ expansion of the vertex function has a simple zero at $\nu=1$. Therefore, the only surviving endpoint contribution comes from taking the second term of \eqref{eq:fp} for all three spectral parameters,\footnote{A single endpoint involves two vertex functions, while two endpoints involve all three. In either case, the number of zeros exceeds the number of poles by one, so the contribution vanishes as $\nu\to1$.}
\begin{equation}
\lim_{\nu\to 1} \left[\Lambda^{2-2\nu}\Gamma(2-2\nu)\right]^3 \times \frac{-I_\Delta(0,0,0)}{8(k_1k_2k_3)^{3-2\nu}} \left[\frac{2\Gamma(\tfrac32-\nu)}{\sqrt{\pi}\,\Gamma(1-\nu)}\right]^3 = -\frac{I_\Delta(0,0,0)}{8k_1k_2k_3}.
\end{equation}
On the other hand, since $J_{-1}(z) = -J_1(z)$, the subtracted integral tends to $\cT_1$. Combining these two contributions, we have
\begin{equation}
\cT_{-1}
=\cT_1-\frac{I_\Delta(0,0,0)}{8k_1k_2k_3}
=\cT_1-\frac{1}{64(k_1k_2k_3)^2}.
\label{eq:nu-one}
\end{equation}

As for $1<\nu<3/2$, we can safely take $\Lambda\to\infty$ in \eqref{eq:fp}, so that the analytic continuation is defined by the finite part (denoted by FP) of the integral
\begin{equation}
\FP\!\int_0^\infty\dd p_\ell\,p_\ell^{1-2\nu}f(p_\ell)
=\int_0^\infty\dd p_\ell\,p_\ell^{1-2\nu}
\bigl[f(p_\ell)-f(0)\bigr].
\label{eq:fp-simple}
\end{equation}
Applying \eqref{eq:fp-simple} successively to all three spectral parameters then defines the analytic continuation of $\cT_{-\nu}$ to $1< \nu <3/2$, and hence the bispectrum for arbitrary $m>0$.

We can now extend the analyticity argument in
Sec.~\ref{sec:anacont} to the complementary series.
First, the analytic region of the integrand at fixed $p_i>0$
is independent of the internal mass, as can be seen from
\eqref{eq:VtoF} and \eqref{eq:kernelf}.
Furthermore, the endpoint estimates derived above remain
uniform on compact subsets of the region \eqref{eq:fracrhp}.\footnote{This follows from \eqref{eq:vertdeb} applied to
the momentum-dependent denominators in \eqref{eq:VtoF}
and \eqref{eq:inffk}, together with the mass-independent
bound on $\mathcal A$ derived in App.~\ref{app:bounds}.}
In particular, the subtraction in \eqref{eq:fp} preserves
analyticity in $x$ and $\lambda$ and leaves an integrable
remainder of order $p_\ell^{2-2\nu}$ at each lower endpoint.
The additional contribution at $\nu=1$ in \eqref{eq:nu-one}
simply gives a constant $-1/64$ in the shape function.
Therefore, under the same condition \eqref{eq:branchcon},
$\mathcal S_z(x)$ is analytic throughout $\Omega_z$ also
for the complementary series.

\subsection{Special limits}

\paragraph{Conformally coupled scalar.}
At $m^2=2$, the two orders are $\mu=\pm 1/2$. Substituting $J_{1/2}(u)=\sqrt{2/(\pi u)}\sin u$ and $J_{-1/2}(u)=\sqrt{2/(\pi u)}\cos u$ into \eqref{eq:VtoF} gives
\begin{equation}
V_{\pm1/2}(k;p,p')=
\frac{k}{\pi\sqrt{pp'}}
\left[\frac{1}{k^2+(p-p')^2}\mp\frac{1}{k^2+(p+p')^2}\right].
\label{eq:V-half}
\end{equation}
Inserting \eqref{eq:V-half} into \eqref{eq:hyp} and summing over $\mu=\pm1/2$, we can equivalently write the bispectrum as
\begin{equation}
\left.B\right|_{m^2=2}
=-\frac{1}{8\pi^3}
\int_{-\infty}^{+\infty}\dd p_1\dd p_2\dd p_3\,
\frac{I_\Delta(p_1,p_2,p_3)}
{[k_1^2+(p_2-p_3)^2][k_2^2+(p_3-p_1)^2][k_3^2+(p_1-p_2)^2]}.
\label{eq:unfold}
\end{equation}
We then change variables from $(p_1,p_2,p_3)$ to $(q_1,q_2,p_3)$, where $q_1=p_3-p_2$ and $q_2=p_1-p_3$. The Jacobian is unity. Since $p_1-p_2=q_1+q_2$, only $I_\Delta$ in \eqref{eq:unfold} depends on $p_3$. In the Feynman parameter representation \eqref{eq:trifp}, we use $\xi_1+\xi_2+\xi_3=1$ to write
\begin{align}
\xi^TY\xi
&=\xi_1(p_3+q_2)^2+\xi_2(p_3-q_1)^2+\xi_3p_3^2
+\xi_2\xi_3 k_1^2+\xi_1\xi_3 k_2^2+\xi_1\xi_2 k_3^2\nonumber\\
&=(p_3+\xi_1q_2-\xi_2q_1)^2\nonumber\\
&\quad+\xi_2\xi_3(k_1^2+q_1^2)+\xi_1\xi_3(k_2^2+q_2^2)+\xi_1\xi_2[k_3^2+(q_1+q_2)^2].
\label{eq:conformal-shifted}
\end{align}
Shifting $p_3$ and using $\int_{-\infty}^{+\infty}\dd p_3\,(p_3^2+a)^{-3/2}=2/a$, we obtain
\begin{align}
&8\pi\int_{-\infty}^{+\infty}\dd p_3\,I_\Delta(p_3+q_2,p_3-q_1,p_3)\nonumber\\
&\qquad=\int_0^\infty\dd\xi_1\dd\xi_2\dd\xi_3\,
\frac{\delta(1-\xi_1-\xi_2-\xi_3)}
{\xi_2\xi_3(k_1^2+q_1^2)+\xi_1\xi_3(k_2^2+q_2^2)+\xi_1\xi_2[k_3^2+(q_1+q_2)^2]}\nonumber\\
&\qquad\equiv T_4\bigl(k_1^2+q_1^2,k_2^2+q_2^2,k_3^2+(q_1+q_2)^2\bigr).
\label{eq:T4}
\end{align}
Here $T_4$ is the four-dimensional Euclidean scalar triangle integral with massless internal lines and three off-shell external legs, normalized as in~\cite{Henn:2026lfz}.
Inserting this result into \eqref{eq:unfold} leaves a double integral over $q_1$ and $q_2$,
\begin{equation}
\displaystyle
\left.B\right|_{m^2=2}
=-\frac{1}{64\pi^4}\int_{-\infty}^{+\infty}\dd q_1\dd q_2\,
\frac{T_4(k_1^2+q_1^2,k_2^2+q_2^2,k_3^2+(q_1+q_2)^2)}
{(k_1^2+q_1^2)(k_2^2+q_2^2)[k_3^2+(q_1+q_2)^2]},
\label{eq:dressed}
\end{equation}
which can be further evaluated in closed form as in \cite{Henn:2026lfz}.

\paragraph{Massless limit.}
We now consider the massless limit $m\to0$, in which $\delta\equiv 3-2\nu\sim 2m^2/3$. Since $\cT_\nu$ remains finite in this limit, we focus on $\cT_{-\nu}$. In \eqref{eq:VtoF}, each vertex function develops a late-time pole through the factor $\Gamma(3/2-\nu)=\Gamma(\delta/2)\sim 2/\delta$. We also note that only the zeroth term $1/\Gamma(1-\nu)$ of the regularized hypergeometric series contributes to the residue. Thus, for fixed $p,p'>0$,
\begin{equation}
V_{-\nu}(k;p,p')\sim -\frac{2k}{\pi\delta}(pp')^{-3/2+\delta/2}.
\label{eq:V-IR}
\end{equation}
After factoring out $(pp')^{-\nu}$, the omitted terms are regular as either spectral parameter tends to zero. Substituting \eqref{eq:V-IR} into \eqref{eq:hyp} and using $\cA=p_1p_2p_3 I_\Delta$, we obtain
\begin{equation}
\cT_{-\nu}\sim \frac{1}{(\pi\delta)^3}\,
\FP\!\int_0^\infty\prod_{\ell=1}^3
\bigl(\dd p_\ell\,p_\ell^{-2+\delta}\bigr)\,I_\Delta(p_1,p_2,p_3).
\label{eq:massless-spectral}
\end{equation}

Writing $I_\Delta$ as the loop integral in \eqref{eq:tri3d}, we see that the three spectral integrals factorize at fixed $\bq$. For $0<\delta<1$ and $q>0$, applying \eqref{eq:fp-simple} to a single propagator gives
\begin{align}
\FP\!\int_0^\infty\frac{\dd p\,p^{-2+\delta}}{q^2+p^2}
&=\int_0^\infty\dd p\,p^{-2+\delta}
\left(\frac{1}{q^2+p^2}-\frac{1}{q^2}\right)\nonumber\\
&=-\frac{1}{q^2}\int_0^\infty\frac{\dd p\,p^\delta}{q^2+p^2}
=-\frac{\pi}{2\cos(\pi\delta/2)}\frac{1}{q^{3-\delta}}.
\label{eq:massless-line}
\end{align}
Using \eqref{eq:massless-line} for all three internal lines in \eqref{eq:massless-spectral}, we find
\begin{equation}
\cT_{-\nu}\sim -\frac{1}{8\delta^3\cos^3(\pi\delta/2)}
\int\!\frac{\dd^3\bq}{(2\pi)^3}\,
\frac{1}{(q\,|\bq+\bk_3|\,|\bq-\bk_2|)^{3-\delta}}.
\label{eq:massless-loop}
\end{equation}
The loop integral in \eqref{eq:massless-loop} is dominated by the three soft regions, $\bq\to0$, $\bq\to-\bk_3$ and $\bq\to\bk_2$. For example, in the region $q \ll k_{2,3}$, we can set $\bq=0$ in the other two propagators, and this region contributes
\begin{equation}
  \frac{1}{(k_2k_3)^{3-\delta}}\int_{q\ll k_{2,3}} \frac{\dd^3\bq}{(2\pi)^3}\,q^{-3+\delta} \sim \frac{1}{2\pi^2\delta k_2^3k_3^3},\qquad \delta\to0^+
\end{equation}
to the loop integral. Adding the two cyclic permutations and using $\delta \sim 2m^2/3$, we obtain
\begin{equation}
B\sim-\frac{81(k_1^3+k_2^3+k_3^3)}{256\pi^2 m^8(k_1k_2k_3)^3}, \quad m\to 0,
\label{eq:IR}
\end{equation}
which is a local shape that diverges as $m^{-8}$ in the massless limit.
\paragraph{Heavy mass limit.}
Finally, we consider the heavy mass limit $m\to\infty$, where $\nt=\sqrt{m^2-9/4}\sim m$. Since $\cT_{-\ii\nt}=\cT_{\ii\nt}^*$, it suffices to compute $\cT_{\ii\nt}$. Setting $\chi=(k^2+p^2+p'^2)/(2pp')$, we combine the hypergeometric representation of the associated Legendre function $Q_{-1/2+\ii\nt}^1(\chi)$~\cite{DLMF} with its uniform asymptotic expansion~\cite{Cohl:2018} to get
\begin{equation}
\Ft\!\left[\begin{matrix}\frac{2\ii\nt+3}{4},\frac{2\ii\nt+5}{4}\\\ii\nt+1\end{matrix}\middle|\frac{1}{\chi^2}\right]
\sim\frac{\ii\nt(2\chi)^{\ii\nt+3/2}\sqrt{\operatorname{arccosh}\chi}}
{2\sqrt{\pi}\,\Gamma(\ii\nt+\frac32)(\chi^2-1)^{3/4}}\,
K_1\!\left(\ii\nt\,\operatorname{arccosh}\chi\right),
\qquad \nt\to+\infty,
\label{eq:heavy-hypergeometric}
\end{equation}
where we used \eqref{eq:hankel2rot} to write $H_1^{(2)}(z)=-2K_1(\ii z)/\pi$. Substituting \eqref{eq:heavy-hypergeometric} into \eqref{eq:VtoF}, we obtain
\begin{equation}
V_{\ii\nt}(k;p,p')\sim
\frac{\ii\nt k\sqrt{\operatorname{arccosh}\chi}}{\pi(pp')^{3/2}(\chi^2-1)^{3/4}}\,
K_1\!\left(\ii\nt\,\operatorname{arccosh}\chi\right).
\label{eq:heavy-vertex-uniform}
\end{equation}
For fixed $\chi>1$, the large-argument expansion $K_1(u)\sim\sqrt{\pi/(2u)}\,e^{-u}$~\cite{DLMF} gives a rapidly oscillating factor $e^{-\ii\nt\,\operatorname{arccosh}\chi}$ in \eqref{eq:heavy-vertex-uniform}, suppressing the contribution from this region. We therefore consider the region where all three $\chi_i$ approach unity, which requires $p_i\to\infty$ with $p_i/p_j\to1$ for all pairs.

To evaluate this contribution, we again use the variables $(q_1,q_2,p_3)$ introduced below \eqref{eq:unfold}. Since $p_i>0$ in \eqref{eq:hyp}, the integration ranges are $p_3>0$, $q_1<p_3$ and $q_2>-p_3$. As $p_3\to\infty$ with $q_1,q_2$ fixed, \eqref{eq:chis} gives
\begin{equation}
\begin{cases}
\operatorname{arccosh}\chi_1\sim\sqrt{\chi_1^2-1}\sim\dfrac{\sqrt{k_1^2+q_1^2}}{p_3},\\[6pt]
\operatorname{arccosh}\chi_2\sim\sqrt{\chi_2^2-1}\sim\dfrac{\sqrt{k_2^2+q_2^2}}{p_3},\\[6pt]
\operatorname{arccosh}\chi_3\sim\sqrt{\chi_3^2-1}\sim\dfrac{\sqrt{k_3^2+(q_1+q_2)^2}}{p_3}.
\end{cases}
\label{eq:heavy-chi}
\end{equation}
We therefore take the limit $\nt\to+\infty$ with $p_3/\nt$ fixed, so that the argument of $K_1$ in \eqref{eq:heavy-vertex-uniform} remains of order unity for each of the three vertex functions. In this region, \eqref{eq:area} gives $\cA\sim1/(32\pi)$, and all three vertex functions in \eqref{eq:heavy-vertex-uniform} reduce to
\begin{align}
V_{\ii\nt}(k;p,p')
&\sim\frac{\ii\nt k}{\pi p_3^2\sqrt{k^2+(p-p')^2}}\,
K_1\!\left(\frac{\ii\nt}{p_3}\sqrt{k^2+(p-p')^2}\right)\nonumber\\
&=\frac{1}{p_3}\int_{\mathbb R}\frac{\dd s}{2\pi}\,
e^{\ii s(p-p')-k\sqrt{s^2-\nt^2/p_3^2}},
\label{eq:heavy-vertex}
\end{align}
where in the second line we have used the standard Fourier cosine transform~\cite{Gradshteyn}.

Substituting \eqref{eq:heavy-vertex} into \eqref{eq:hyp}, we can extend the integrations over \(q_1\) and \(q_2\) to the entire real axis at leading order since \(p_3\to\infty\). We then have
\begin{equation}
\int_{-\infty}^{+\infty}\dd q_1\dd q_2\,
e^{\ii(s_1-s_3)q_1+\ii(s_2-s_3)q_2}
=(2\pi)^2\delta(s_1-s_3)\delta(s_2-s_3).
\label{eq:heavy-deltas}
\end{equation}
We use the two delta functions in \eqref{eq:heavy-deltas} to integrate out $s_1$ and $s_2$, leaving $s_3$ as the only Fourier variable. The three external momenta then enter the exponential through their sum $\kT$. Integrating first over $p_3$ and then over $s_3$, we obtain
\begin{align}
\cT_{\ii\nt}
&\sim -\frac{1}{256\pi k_1k_2k_3}
\int_{-\infty}^{+\infty}\frac{\dd s_3}{2\pi}
\int_0^\infty\frac{\dd p_3}{p_3^3}\,
e^{-\kT\sqrt{s_3^2-\nt^2/p_3^2}}\nonumber\\
&=\frac{1}{256\pi\nt^2 k_1k_2k_3\kT^2}
\int_{-\infty}^{+\infty}\frac{\dd s_3}{2\pi}\,
(1+\kT|s_3|)e^{-\kT|s_3|}\nonumber\\
&=\frac{1}{128\pi^2\nt^2 k_1k_2k_3\kT^3}.
\label{eq:heavy-branch}
\end{align}
Adding the complex conjugate contribution and using $\nt^2\sim m^2$, we obtain
\begin{equation}
B\sim\frac{1}{64\pi^2m^2 k_1k_2k_3\kT^3},\qquad m\to\infty.
\label{eq:EFT}
\end{equation}
This is the equilateral shape generated by the contact interaction
\begin{equation}
\mathcal L_{\mathrm{eff}}\supset
\frac{g^3}{192\pi^2m^2}\,a\varphi'^3,
\label{eq:heavy-cubic}
\end{equation}
as expected from the effective field theory of a heavy scalar triangle loop.

\section{Numerical evaluation and shapes}
\label{sec:numerics}

Constructing bispectrum templates for CC searches requires evaluating the shape function $\mathcal S$ at many momentum configurations, and the radial spectral representation \eqref{eq:hyp} offers two advantages for this purpose. First, we have already evaluated the radial integrals and the loop momentum integral analytically in \eqref{eq:VtoF} and \eqref{eq:tri3d}, leaving only three spectral integrals. Second, we can use the known singularities of the vertex functions to resolve the narrow ridges that develop in squeezed configurations.

We use nested composite Gauss--Legendre (GL) quadrature with $N$ nodes per panel. For definiteness, we integrate over $p_1$, $p_2$, and $p_3$ in this order. We divide each integration range into a first panel $[0,c_\ell]$, an intermediate region $[c_\ell,P_\ell]$, and a tail $[P_\ell,\infty)$.\footnote{In practice, we choose $c_1=\min\{\sqrt{p_2^2+k_3^2},\sqrt{p_3^2+k_2^2}\}/6$, $c_2=\min\{k_3,\sqrt{p_3^2+k_1^2}\}/6$, $c_3=k_{\min}/6$, $P_1=100\max\{p_2,p_3,k_{\max}\}$, $P_2=100\max\{p_3,k_{\max}\}$, and $P_3=1000k_{\max}$, where $k_{\min}=\min_i k_i$ and $k_{\max}=\max_i k_i$.}
In the intermediate region, the singularities of the vertex function $V_\mu(k_i;p_j,p_k)$ in \eqref{eq:VtoF} at $p_j=p_k\pm\ii k_i$ produce ridges of width $O(k_i)$ centered at $p_j=p_k$. Starting from $x_0=c_\ell$, we set $x_{e+1}=\min\{P_\ell,x_e+h_\ell(x_e)/2\}$, where $h_\ell(x)$ is the minimum of the distances from $x$ to the origin and to the singularities determined by the fixed outer nodes. Explicitly, we have
\begin{equation}
\begin{cases}
h_1(x)=\min\left\{x,\sqrt{(x-p_2)^2+k_3^2},\sqrt{(x-p_3)^2+k_2^2}\right\},\\
h_2(x)=\min\left\{x,\sqrt{(x-p_3)^2+k_1^2}\right\},\\
h_3(x)=x.
\end{cases}
\end{equation}
This prescription refines the grid near each ridge and uses wider panels elsewhere. On each panel $[x_e,x_{e+1}]$, we linearly map the $N$ GL nodes from $[-1,1]$ to the panel and multiply the corresponding weights by $(x_{e+1}-x_e)/2$.

On the first panel, we set $p_\ell=c_\ell t$ and factor out the endpoint power $t^{1+2\mu}$. Let $t_a$ and $w_a$ be the $N$ GL nodes and weights on $[0,1]$, and let $L_a(t)$ be the Lagrange basis polynomials satisfying $L_a(t_b)=\delta_{ab}$. For a general integrand $t^\alpha f(t)$ with $\operatorname{Re}\alpha>-1$ and $f(t)$ regular at the origin, we interpolate $f(t)$ at these nodes and integrate the interpolant against $t^\alpha$ analytically to obtain
\begin{equation}
\int_0^1\dd t\,t^\alpha f(t)
\approx\sum_{a=1}^N\widetilde w_a(\alpha)\,t_a^\alpha f(t_a),
\qquad
\widetilde w_a(\alpha)=t_a^{-\alpha}\int_0^1\dd t\,t^\alpha L_a(t).
\label{eq:gl-weights}
\end{equation}
The factor $t_a^{-\alpha}$ allows us to apply the modified weights directly to the full integrand. On the first panel, the weight at $p_\ell=c_\ell t_a$ is $c_\ell\widetilde w_a(1+2\mu)$.\footnote{For $1<\nu<3/2$, we analytically continue the sum with weights $\widetilde w_a(1-2\nu)$ as in Sec.~\ref{sec:sing}. Near $\nu=1$, we evaluate the bispectrum by symmetric Richardson extrapolation in $\nu$.}
We map each tail to the unit interval by $p_\ell=P_\ell/t$. Motivated by \eqref{eq:endpoints}, we use the weights $P_\ell\widetilde w_a(5+2\mu)/t_a^2$ for $\ell=1,2$. For $\ell=3$, we use $P_3w_a/t_a^2$, where $w_a=\widetilde w_a(0)$ is the ordinary GL weight. The factor $P_\ell/t_a^2$ is the Jacobian in both cases. The resulting approximation to the bispectrum is
\begin{equation}
B_N=-\frac{1}{8k_1k_2k_3}\sum_{\mu=\pm\ii\nt}\sum_i W^{(3)}_{\mu,i}\sum_j W^{(2)}_{\mu,j|i}\sum_l W^{(1)}_{\mu,l|ji}\,F_\mu(p_1^{l|ji},p_2^{j|i},p_3^i),
\label{eq:BN}
\end{equation}
where $F_\mu$ is the integrand in \eqref{eq:hyp} and $W_\mu^{(\ell)}$ are the quadrature weights for $p_\ell$. The sums run over all nodes of the respective grids, with the indices after the vertical bar specifying the fixed outer nodes. For a fixed number of panels, the computational cost scales as $N^3$. The corresponding approximation to the shape function is $\mathcal S_N=(k_1k_2k_3)^2 B_N$.

\begin{figure}[t]
\centering
\includegraphics[width=0.95\linewidth]{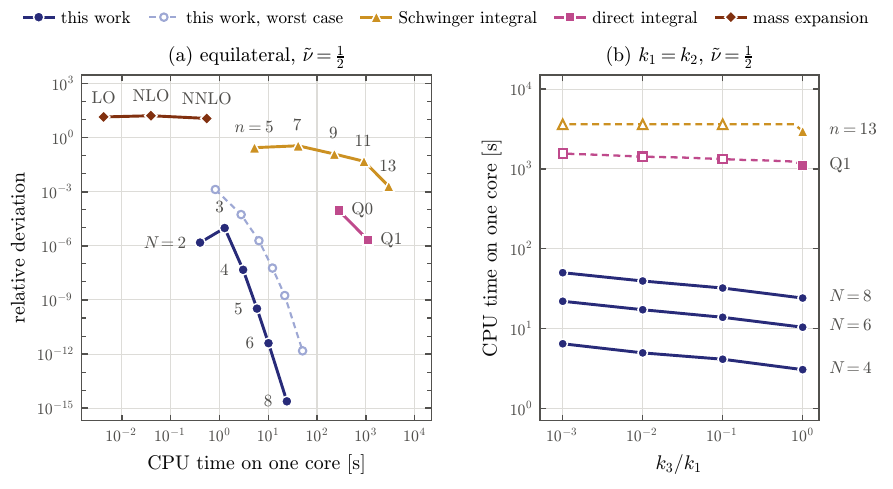}
\caption{Accuracy and CPU time for various methods at $\nt=1/2$. Circles denote our results, triangles the Schwinger integral~\cite{Borinsky:2026roj}, squares the direct integral~\cite{McCune:2026vqb}, and diamonds the mass expansion~\cite{Ahmed:2026xek}. (a) Relative deviation from $\mathcal S_{10}$ versus CPU time. Filled symbols refer to the equilateral configuration. For each $N$, the open circle gives the maximum deviation and maximum CPU time of our method, taken separately over six configurations, including squeezed and nearly folded triangles. (b) CPU time versus $k_3/k_1$ for $k_1=k_2$. Filled symbols denote measurements and open symbols denote estimates based on the number of distinct SK branches or the grid size.}
\label{fig:efficiency}
\end{figure}

We evaluate the full shape $\mathcal S$ using \eqref{eq:BN}, the seven-dimensional Schwinger integral of~\cite{Borinsky:2026roj}, and the direct integration over vertex times and loop momentum implemented in \texttt{dscorr}~\cite{McCune:2026vqb}.\footnote{We run all three numerical methods on a single 2.7\,GHz Intel Xeon core. We use both public codes without modification, with $n=5,7,9,11,13$ nodes per dimension for~\cite{Borinsky:2026roj} ($n=15$ in their production runs) and grid levels Q0 and Q1 for \href{https://github.com/amara-mccune/dscorr}{\texttt{dscorr} v1.0}.}
We also include the mass expansion about conformal coupling through $\mathcal O((m^2-2)^2)$, the highest order derived in~\cite{Ahmed:2026xek} for arbitrary external momenta.\footnote{In the notation of~\cite{Ahmed:2026xek}, $\mathcal S=-k_1k_2k_3\mathcal C/(64\pi^2)$. Since $\delta=1/2-\nu$ is complex for principal series fields, we re-expand in $m^2-2=\delta-\delta^2$ so that each term is manifestly real. For Fig.~\ref{fig:efficiency}(a), we use the closed form at LO and the unmodified ancillary code of~\cite{Ahmed:2026xek} for the higher orders at 30-digit precision on a 2.3\,GHz core. We divide the timings by $1.34$, the measured ratio of our code's runtimes on the two cores.}
We reproduce all 20 \texttt{dscorr} values of $\mathcal S$ at $\nt=0.5,0.7$ with relative deviations below $10^{-5}$.

Fig.~\ref{fig:efficiency}(a) compares accuracy and CPU time at $\nt=1/2$. For each configuration, we measure the relative deviation from $\mathcal S_{10}$. At the equilateral point, our quadrature at $N=4$ achieves a relative deviation of $4.7\times10^{-8}$ in $3.1$\,s. From $N=3$ onward, the deviation decreases approximately geometrically with $N$, reaching the $10^{-15}$ level in $24$\,s at $N=8$. At $N=4$, our quadrature is about $10^3$ times faster than the Schwinger integral at $n=13$ and $360$ times faster than \texttt{dscorr} at Q1, with smaller deviations in both comparisons.

Fig.~\ref{fig:efficiency}(b) compares CPU times as $k_3/k_1$ decreases from $1$ to $10^{-3}$ with $k_1=k_2$. At this mass ($m^2=5/2$), the relative deviation of the mass expansion truncated at NNLO grows from about $12$ to $9.2\times10^2$ over this range. We therefore restrict the timing comparison to the three numerical integration methods. Our method is much faster than the other two for every momentum configuration shown.

\begin{figure}[t]
\centering
\includegraphics[width=0.95\textwidth]{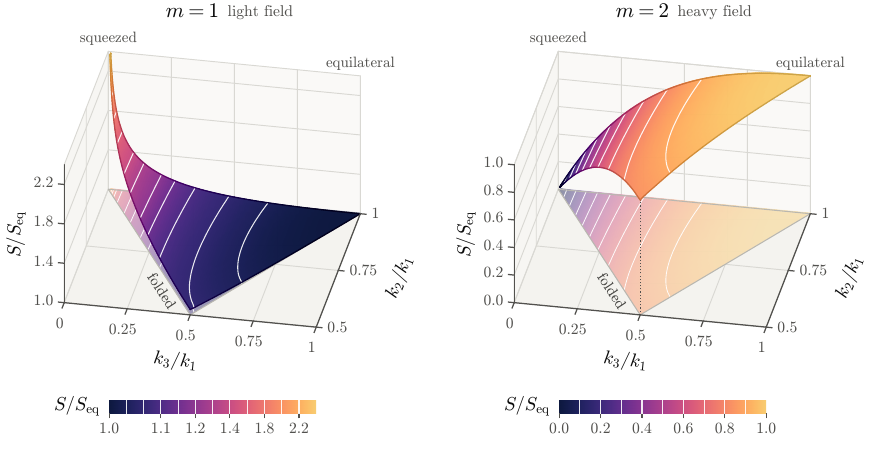}
\caption{Normalized triangle shapes $\mathcal S/\mathcal S_{\rm eq}$ for $m=1$ (left) and $m=2$ (right), where $\mathcal S_{\rm eq}\equiv\mathcal S(1,1,1)$ for each mass. We show the region $k_1-k_2\leq k_3\leq k_2\leq k_1$. The color map on the base plane is a projection of the surface above it. White lines indicate contours of constant $\mathcal S/\mathcal S_{\rm eq}$. Each panel has its own color scale.}
\label{fig:shapes}
\end{figure}

Fig.~\ref{fig:shapes} shows the normalized shapes across the physical region for scalar fields in both the principal and complementary series. For $m=1$, the normalized shape grows as $(k_3/k_1)^{2-2\nu}=(k_3/k_1)^{2-\sqrt{5}}$ in the squeezed limit, more slowly than the local shape recovered in the massless limit \eqref{eq:IR}. For $m=2$, $\mathcal S$ peaks at the equilateral point and vanishes linearly as $k_3/k_1\to0$, closely resembling the equilateral shape generated by the effective interaction \eqref{eq:heavy-cubic}. Both shapes are smooth along the folded edge away from the squeezed point, as expected for BD initial conditions.

\section{Conclusions and outlook}
\label{sec:conclusions}

Loop-level cosmological correlators play a central role both in the study of quantum corrections in field theories on dS spacetime and in CC phenomenology.
Compared to their flat-space counterparts, however, they are considerably more difficult to compute, and our analytic understanding of loop diagrams with generic internal masses remains limited beyond the bubble topology.

In this work, we present a three-dimensional radial spectral representation for the contribution of a massive scalar triangle to the inflaton bispectrum.
As we have shown, this representation allows us to study the analytic structure of the corresponding shape function $\mathcal S_z(x)$ throughout the complex $x=k_1/\kT$ plane, with $z=k_3/\kT$ held fixed in the physical range $0<z<1/2$.
Under the numerically tested condition \eqref{eq:branchcon}, we find that for any positive internal mass, $\mathcal S_z(x)$ is analytic everywhere off the two branch cuts $(-\infty,0]$ and $[1-z,+\infty)$ shown in Fig.~\ref{fig:pana}.
For a scalar in the principal series, we have further determined the asymptotic behavior of the shape function near all three branch points.
In the two soft limits, $x\to0$ and $y=1-z-x\to0$, the leading contribution is an analytic background linear in the soft momentum ratio.
The leading nonanalytic terms scale as $x^{2\pm2\ii\nt}$ and $y^{2\pm2\ii\nt}$, respectively.
In the physical squeezed limit, these terms reproduce the leading CC signal found in \cite{Qin:2026yuo}, with logarithmic oscillations of frequency $2\nt$.
At infinity, we find that the leading total energy singularity is proportional to $x\log x$, with a coefficient independent of the mass of the scalar in the loop.
Knowing the analytic structure of $\mathcal S_z(x)$, we can express the full shape function as a dispersion integral.
The asymptotic behavior at all three branch points naturally suggests making one subtraction at each of the two soft points, so that both subtraction constants vanish.
Crossing symmetry then allows us to reconstruct the full shape from its discontinuity across a single cut, and the resulting double-subtracted dispersion relation \eqref{eq:intro-dispersion} extends the dispersive bootstrap method developed in \cite{Liu:2024xyi,Liu:2026jzn} to the massive scalar triangle.
These results represent the state of the art in our understanding of the analytic structure of loop-level cosmological correlators beyond bubbles.

By continuing the radial spectral representation to the complementary series, we can study the triangle for any positive internal mass.
For a conformally coupled scalar, the spectral integral reduces to the double integral \eqref{eq:dressed} involving the massless scalar triangle in four-dimensional flat space~\cite{Henn:2026lfz}.
In the massless limit, we obtain a local shape whose amplitude grows as $m^{-8}$, while in the heavy mass limit we recover the equilateral shape generated by the effective interaction \eqref{eq:heavy-cubic}, with an amplitude proportional to $m^{-2}$.
The same representation is particularly useful for numerical computations, since only three spectral integrals remain after we perform the vertex integrals and the spatial loop integral analytically.
Indeed, our method is substantially faster than the other two numerical integration methods for every momentum configuration shown in Fig.~\ref{fig:efficiency}.
To our best knowledge, this is the fastest numerical algorithm to date for evaluating the full massive scalar triangle in any kinematic region from an exact loop integral.

Several questions concerning the analytic structure of cosmological correlators deserve further study.
It would be desirable to establish the analyticity of $\mathcal S_z(x)$ in $\Omega_z$ without relying on the numerical check of \eqref{eq:branchcon}.
It is also worth noting that tree-level single exchange and one-loop bubble exchange give rise to the same two cuts in the complex $x$ plane after summing over permutations~\cite{Liu:2024xyi,Liu:2026jzn}.
The appearance of the same two cuts for these diagrams then naturally leads us to ask how general this analytic structure is.
Furthermore, the bispectrum shape depends on two independent momentum ratios, of which we have held one fixed in the physical region.
A more challenging problem would be to determine the joint analytic structure of $\mathcal S(x,1-x-z,z)$ when both $x$ and $z$ are complex.

For phenomenological studies of CC physics, we would also like to extend our method to other interactions and to particles of higher spin.
Of particular interest are models with a chemical potential, in which enhanced particle production can lead to large CC signals~\cite{Wang:2019gbi,Wang:2020ioa,Sou:2021juh}.
An extension of the radial spectral representation to these models would allow us to construct fast and accurate templates for the full bispectrum and search for these signals in CMB and LSS data. We leave all these questions for future work.

\acknowledgments

We thank Enrico Pajer and Zhong-Zhi Xianyu for useful discussions.
Q.C. is supported by NSFC Grant No. 12275273 and funds from the Chinese Academy of Sciences. Z.Q. is supported by the China Scholarship Council (CSC). Y.Y. is supported by the KIAS New Generation Research Program under Grant No. PG105801. This work used GPT-6 Astra, Opus-5.5 and Fable-5.2 to assist with literature searches, exploratory calculations and language editing. All AI outputs were independently cross-checked and verified.

\appendix

\section{Special functions}
\label{app:special-functions}

We collect the definitions and properties of the Bessel, Hankel, and hypergeometric functions used in the main text. Further details can be found in \cite{DLMF}.

\subsection{Bessel and Hankel functions}
\label{app:bessel}

We use the principal branches on $\mathbb C\setminus(-\infty,0]$. The Bessel function of the first kind is defined by
\begin{equation}
J_\mu(u)=\left(\frac{u}{2}\right)^\mu
\sum_{n=0}^{\infty}\frac{(-u^2/4)^n}{n!\,\Gamma(n+\mu+1)}.
\label{eq:besjdef}
\end{equation}
For noninteger $\mu$, the two Hankel functions are defined by
\begin{align}
H_\mu^{(1)}(u)&=\frac{J_{-\mu}(u)-e^{-\ii\pi\mu}J_\mu(u)}{\ii\sin(\pi\mu)},
\label{eq:hankel1def}\\
H_\mu^{(2)}(u)&=\frac{e^{\ii\pi\mu}J_\mu(u)-J_{-\mu}(u)}{\ii\sin(\pi\mu)},
\label{eq:hankel2def}
\end{align}
while the modified Bessel functions of the first and second kinds are defined by
\begin{align}
I_\mu(u)&=\left(\frac{u}{2}\right)^\mu
\sum_{n=0}^{\infty}\frac{(u^2/4)^n}{n!\,\Gamma(n+\mu+1)},
\label{eq:besidef}\\
K_\mu(u)&=\frac{\pi}{2\sin(\pi\mu)}\bigl[I_{-\mu}(u)-I_\mu(u)\bigr] = K_{-\mu}(u).
\label{eq:besselkdef}
\end{align}
The sums in the definitions of $J_\mu$ and $I_\mu$ converge absolutely for every finite $u$. The integer-order values of $H_\mu^{(1,2)}$ and $K_\mu$ are obtained by analytic continuation in $\mu$. Furthermore, the series \eqref{eq:besjdef} and \eqref{eq:besidef} give the principal-branch relation
\begin{equation}
J_\mu(\pm\ii u)=e^{\pm\ii\pi\mu/2}I_\mu(u),\qquad \operatorname{Re}u>0.
\label{eq:besirot}
\end{equation}

For the Wick rotation in Sec.~\ref{sec:eads}, we apply \eqref{eq:besirot} to the Hankel definitions \eqref{eq:hankel1def} and \eqref{eq:hankel2def}. Expressing $I_{-\mu}$ in terms of $I_\mu$ and $K_\mu$ using \eqref{eq:besselkdef} then gives
\begin{align}
H_\mu^{(1)}(\pm\ii u)
&=\frac{e^{\mp\ii\pi\mu/2}I_{-\mu}(u)-e^{-\ii\pi\mu}e^{\pm\ii\pi\mu/2}I_\mu(u)}{\ii\sin(\pi\mu)}
\nonumber\\
&=\frac{2}{\pi\ii}e^{\mp\ii\pi\mu/2}K_\mu(u)
  +(1\mp1)e^{-\ii\pi\mu/2}I_\mu(u),
\label{eq:hankel1rot}\\
H_\mu^{(2)}(\pm\ii u)
&=\frac{e^{\ii\pi\mu}e^{\pm\ii\pi\mu/2}I_\mu(u)-e^{\mp\ii\pi\mu/2}I_{-\mu}(u)}{\ii\sin(\pi\mu)}
\nonumber\\
&=-\frac{2}{\pi\ii}e^{\mp\ii\pi\mu/2}K_\mu(u)
  +(1\pm1)e^{\ii\pi\mu/2}I_\mu(u).
\label{eq:hankel2rot}
\end{align}
To obtain the Wick-rotated propagators \eqref{eq:Drot1} and \eqref{eq:Drot2}, we use \eqref{eq:hankel1rot} and \eqref{eq:hankel2rot} to rotate the BD mode and its conjugate, then use \eqref{eq:besselkdef} to write the result in terms of $G_\pm$.

For the proof of \eqref{eq:hankel} in Sec.~\ref{sec:hyp}, take $q>0$ and $0<r<r'$. We first use \eqref{eq:hankel1def} and \eqref{eq:hankel2def} to write the second Bessel factor $J_\mu(pr')$ as
\begin{equation}
J_\mu(pr')=\frac{H_\mu^{(1)}(pr')+H_\mu^{(2)}(pr')}{2}.
\label{eq:hankelsum}
\end{equation}
Substituting \eqref{eq:hankelsum} into \eqref{eq:hankel} gives
\begin{align}
\int_0^\infty\dd p\;\frac{p\,J_\mu(pr)J_\mu(pr')}{p^2+q^2}
&=\frac12\int_0^\infty\dd p\;\frac{p\,J_\mu(pr)}{p^2+q^2}
\bigl[H_\mu^{(1)}(pr')+H_\mu^{(2)}(pr')\bigr]\nonumber\\
&=\frac12\int_{-\infty}^{\infty}\dd p\;\frac{p\,J_\mu(pr)H_\mu^{(1)}(pr')}{p^2+q^2},
\end{align}
where in the second line we approach the negative real axis from above and use the identities that follow from \eqref{eq:besjdef}--\eqref{eq:hankel2def} for $u>0$,
\begin{align}
J_\mu(-u+\ii0)&=e^{\ii\pi\mu}J_\mu(u),\\
H_\mu^{(1)}(-u+\ii0)
&=\frac{e^{-\ii\pi\mu}J_{-\mu}(u)-J_\mu(u)}{\ii\sin(\pi\mu)}
=-e^{-\ii\pi\mu}H_\mu^{(2)}(u).
\end{align}
We then close this contour in the upper half plane, with a small semicircle around the origin. One can check that the contributions from the large and small semicircles vanish for $\operatorname{Re}\mu>-1$. The only enclosed pole is at $p=\ii q$, so the residue theorem gives
\begin{align}
\frac12\int_{-\infty}^{\infty}\dd p\;\frac{p\,J_\mu(pr)H_\mu^{(1)}(pr')}{p^2+q^2}
&=\frac{\pi\ii}{2}J_\mu(\ii qr)H_\mu^{(1)}(\ii qr')\nonumber\\
&=I_\mu(qr)K_\mu(qr')=g_\mu(q;r,r'),
\end{align}
where we have used \eqref{eq:besirot} and \eqref{eq:hankel1rot}. The case $0<r'<r$ follows by exchanging $r$ and $r'$, and equality at $r=r'$ follows by continuity.

\subsection{Gauss hypergeometric functions}
\label{app:hypergeometric}

The Gauss hypergeometric function and its regularized version are defined for $|u|<1$ by
\begin{align}
{}_2F_1\!\left[\begin{matrix}a,b\\c\end{matrix}\middle|u\right]&=\sum_{n=0}^{\infty}
\frac{(a)_n(b)_n}{(c)_n\,n!}\,u^n,\qquad c\notin\{0,-1,-2,\ldots\},\\
\Ft\!\left[\begin{matrix}a,b\\c\end{matrix}\middle|u\right]&=\sum_{n=0}^{\infty}
\frac{(a)_n(b)_n}{\Gamma(c+n)\,n!}\,u^n.
\end{align}
Here $(a)_n$ denotes the Pochhammer symbol.
For both functions, the principal branch in $u$ is analytic on $\mathbb C\setminus[1,\infty)$ and is obtained by continuation from $|u|<1$. At fixed $u$ in this analytic region, the regularized hypergeometric function is entire in all the indices.

\section{The triangle integral in flat space}
\label{app:flattri}

Let $D_i$ denote the propagator denominator containing $p_i^2$
in \eqref{eq:tri3d}. To evaluate $I_\Delta$, we use the Feynman
parametrization
\begin{equation}
\frac{1}{D_1D_2D_3}
=\Gamma(3)\int_0^\infty\!\dd\xi_1\,\dd\xi_2\,\dd\xi_3\,
\delta(1-\xi_1-\xi_2-\xi_3)\,
\frac{1}{(\xi_1D_1+\xi_2D_2+\xi_3D_3)^3}.
\end{equation}
Shifting the loop momentum to $\boldsymbol\ell=\bq+\xi_2\bk_3-\xi_3\bk_2$ gives
\begin{equation}
\xi_1D_1+\xi_2D_2+\xi_3D_3
=\ell^2+\sum_{i=1}^3\xi_i p_i^2+\xi_2\xi_3 k_1^2+\xi_1\xi_3 k_2^2+\xi_1\xi_2 k_3^2.
\label{eq:trisde}
\end{equation}
Here we used $\xi_1+\xi_2+\xi_3=1$ and $|\bk_2+\bk_3|=k_1$. We collect the Feynman parameters into the column vector $\xi=(\xi_1,\xi_2,\xi_3)^T$ and define the symmetric $3\times3$ matrix $Y$ by
\begin{equation}
Y=\frac{1}{2}
\begin{pmatrix}
2p_1^2 & p_1^2+p_2^2+k_3^2 & p_1^2+p_3^2+k_2^2\\
p_1^2+p_2^2+k_3^2 & 2p_2^2 & p_2^2+p_3^2+k_1^2\\
p_1^2+p_3^2+k_2^2 & p_2^2+p_3^2+k_1^2 & 2p_3^2
\end{pmatrix}.
\end{equation}
Using the constraint on the Feynman parameters, we can write \eqref{eq:trisde} as
\begin{equation}
\xi_1D_1+\xi_2D_2+\xi_3D_3=\ell^2+\xi^TY\xi.
\end{equation}
The shifted momentum integral is radial. Rescaling $\ell$ by $\sqrt{\xi^TY\xi}$ and using $\int_0^\infty \dd u\,u^2/(1+u^2)^3=\pi/16$ gives
\begin{align}
I_\Delta
&=2\int_0^\infty\!\dd\xi_1\dd\xi_2\dd\xi_3\,\delta(1-\xi_1-\xi_2-\xi_3)
  \int\!\frac{\dd^3\boldsymbol\ell}{(2\pi)^3}\,\frac{1}{(\ell^2+\xi^TY\xi)^3}\nonumber\\
&=\frac{1}{16\pi}\int_0^\infty\!\dd\xi_1\dd\xi_2\dd\xi_3\,
\delta(1-\xi_1-\xi_2-\xi_3)\,(\xi^TY\xi)^{-3/2}.
\label{eq:trifp}
\end{align}

To evaluate \eqref{eq:trifp}, we change variables
\begin{equation}
\xi_1\to\frac{p_3}{p_1}\xi_1\xi_3,
\qquad
\xi_2\to\frac{p_3}{p_2}\xi_2\xi_3.
\end{equation}
The Jacobian and the homogeneity of $(\xi^TY\xi)^{-3/2}$ leave an overall factor $1/(p_1p_2p_3)$ and the measure $\dd\xi_3/\xi_3$ for the third variable. The delta function fixes $\xi_3^{-1}=1+p_3\xi_1/p_1+p_3\xi_2/p_2$, so the $\xi_3$ integral gives one. Using $\chi_{1,2,3}$ defined in \eqref{eq:chis}, we obtain
\begin{align}
I_\Delta
&=\frac{1}{16\pi p_1p_2p_3}
\int_0^\infty\!\dd\xi_1\dd\xi_2\,
\bigl[\xi_1^2+2(\chi_3\xi_2+\chi_2)\xi_1+\xi_2^2+2\chi_1\xi_2+1\bigr]^{-3/2}
\nonumber\\
&=\frac{1}{16\pi p_1p_2p_3}
\int_0^\infty\!
\frac{\dd\xi_2}{\sqrt{\xi_2^2+2\chi_1\xi_2+1}
\bigl[\sqrt{\xi_2^2+2\chi_1\xi_2+1}+\chi_3\xi_2+\chi_2\bigr]},
\end{align}
where the second line follows by integrating over $\xi_1$. Changing the remaining variable to $u=(1+\chi_3)(\xi_2+\sqrt{\xi_2^2+2\chi_1\xi_2+1}-1)/[\sqrt{2}\prod_i\sqrt{1+\chi_i}]$ gives
\begin{align}
I_\Delta=&~\frac{1}{8\pi p_1p_2p_3\sqrt{2}\prod_{i=1}^3\sqrt{1+\chi_i}}
\int_0^\infty\frac{\dd u}{u^2+2wu+1}\nonumber\\
=&~\frac{1}{p_1p_2p_3}\,
\frac{w\arccos w}{8\pi(1+\chi_1+\chi_2+\chi_3)\sqrt{1-w^2}},
\end{align}
with $w$ given by \eqref{eq:area}.

\section{Vertex function and bounds for the spectral integral}
\label{app:bounds}

We first evaluate the vertex function in \eqref{eq:VtoF}. We then derive the integrable bound \eqref{eq:specintb} used in Sec.~\ref{sec:anacont}.

\subsection{Evaluation of the vertex function}

To evaluate the radial integral in \eqref{eq:VtoF}, we first take $k,p,p'>0$ and $\operatorname{Re}\mu>-1/2$. We use the Bessel product formula
\begin{equation}
J_\mu(pr)J_\mu(p'r)
=\frac{r^\mu(pp')^\mu}{2^\mu\sqrt\pi\,\Gamma(\mu+\frac12)}
\int_0^\pi\dd\alpha\,(\sin\alpha)^{2\mu}\frac{J_\mu(\ell r)}{\ell^\mu},
\label{eq:bespa}
\end{equation}
where $\ell=\sqrt{p^2+p'^2-2pp'\cos\alpha}$. Inserting \eqref{eq:bespa} into \eqref{eq:VtoF}, we perform the $r$ integral using the Laplace transform
\begin{equation}
\int_0^\infty\dd r\,r^{\mu+1}e^{-kr}J_\mu(\ell r)
=\frac{2^{\mu+1}\Gamma(\mu+\frac32)}{\sqrt\pi}
\frac{k\ell^\mu}{(k^2+\ell^2)^{\mu+3/2}}.
\label{eq:besalap}
\end{equation}
This Laplace transform follows by integrating the series \eqref{eq:besjdef} for $k>\ell$, using the gamma duplication formula, and continuing to all $k>0$.
Combining \eqref{eq:bespa} and \eqref{eq:besalap} cancels the factors of $\ell^\mu$ and gives
\begin{align}
V_\mu(k;p,p')
&=\frac{2\mu+1}{\pi}\,k(pp')^\mu
\int_0^\pi\frac{(\sin\alpha)^{2\mu}\,\dd\alpha}
{[k^2+p^2+p'^2-2pp'\cos\alpha]^{\mu+3/2}}\nonumber\\
&=\sum_{n=0}^\infty
\frac{(2\mu+1)k(pp')^\mu(\mu+\tfrac32)_{2n}(2pp')^{2n}}
{\pi(2n)!(k^2+p^2+p'^2)^{\mu+3/2+2n}}
\int_0^\pi\dd\alpha\,(\sin\alpha)^{2\mu}\cos^{2n}\alpha.
\label{eq:vertang}
\end{align}
In the second line, we have expanded the integrand in powers of $\cos\alpha$, and have omitted the odd powers, whose integrals vanish by symmetry under $\alpha\mapsto\pi-\alpha$. The even powers give
\begin{equation}
\int_0^\pi\dd\alpha\,(\sin\alpha)^{2\mu}\cos^{2n}\alpha
=\frac{\Gamma(\mu+\tfrac12)\Gamma(n+\tfrac12)}{\Gamma(\mu+n+1)}.
\label{eq:vertangm}
\end{equation}
Substituting \eqref{eq:vertangm} into \eqref{eq:vertang} and using the gamma duplication formula gives the hypergeometric expression in \eqref{eq:VtoF}
\begin{equation}
V_\mu(k;p,p')=\frac{2\Gamma(\mu+\frac32)}{\sqrt\pi}\,
\frac{k(pp')^\mu}{(k^2+p^2+p'^2)^{\mu+3/2}}\,
\Ft\!\left[\begin{matrix}\frac{2\mu+3}{4},\frac{2\mu+5}{4}\\\mu+1\end{matrix}\middle|\frac{4p^2p'^2}{(k^2+p^2+p'^2)^2}\right].
\label{eq:ver2f1}
\end{equation}
The angular representation in the first line of \eqref{eq:vertang} and the hypergeometric expression \eqref{eq:ver2f1} both extend by analyticity to $\operatorname{Re}k>0$, with principal branches understood. The equality between the radial integral and the hypergeometric expression further extends to $\operatorname{Re}\mu>-1$.

\subsection{Bounds for the spectral integral}

For $\nt>0$ and fixed $0<z<1/2$, we establish the bound \eqref{eq:specintb} for the spectral representation \eqref{eq:Slam}. With $y=1-z-x$, we regard $\lambda x,\lambda y\in\mathbb C_+$ as independent variables. Then, we have $\lambda z=z(\lambda x+\lambda y)/(1-z)$. In this appendix, we denote $E\subset\mathbb C_+^2$ as an arbitrary compact set.

For any compact set $E_k\subset\mathbb C_+$ and fixed $s>0$, there exists a constant $c_{E_k,s}>0$ such that
\begin{equation}
|k^2+\ell^2|\ge c_{E_k,s}(s^2+\ell^2),\qquad k\in E_k,\quad \ell\ge0.
\label{eq:vertdeb}
\end{equation}
This follows from the absence of zeros of $k^2+\ell^2$ in $\mathbb C_+$ and the uniform convergence of the ratio $|k^2+\ell^2|/(s^2+\ell^2)$ to unity as $\ell\to\infty$. Using this inequality in the angular representation \eqref{eq:vertang}, together with
\begin{equation}
\left|(k^2+\ell^2)^{-\frac32\mp\ii\nt}\right|\le\frac{e^{\pi\nt}}{|k^2+\ell^2|^{3/2}},
\end{equation}
we obtain the uniform bound
\begin{equation}
|V_{\pm\ii\nt}(k;p,p')|\le C_{E_k}\,V_0(s;p,p'),\qquad k\in E_k,\quad p,p'>0.
\label{eq:verhb}
\end{equation}

To bound the kernel, let us denote $\chi_{i,*}$ and $w_*$ as the values of $\chi_i$ and $w$ evaluated at $(k_1,k_2,k_3)=(1,1,2z/(1-z))$. Applying \eqref{eq:vertdeb} to each factor $\sqrt{1+\chi_i}$ gives
\begin{equation}
\frac{1}{\prod_{i=1}^3|\sqrt{1+\chi_i}|}\le\frac{C_E}{\prod_{i=1}^3\sqrt{1+\chi_{i,*}}}.
\label{eq:kerdb}
\end{equation}
Then, we need to bound the function appearing in \eqref{eq:kernelf},
\begin{equation}
f(w)\equiv\int_0^\infty\frac{\dd u}{w+\cosh u}.
\end{equation}
We should note that with the branch condition \eqref{eq:branchcon}, $f(w)$ is analytic. And its integral representation shows that $f(w)$ is nonreal for nonreal $w$ and strictly positive for real $w>-1$. Hence its principal square root is analytic and has positive real part. Therefore, at fixed spectral parameters, $\sqrt{f(w)}$ defines a holomorphic map from $\mathbb C_+^2$ to $\mathbb C_+$. By Cayley transformations centered at $(\lambda x,\lambda y)=(1,1)$ and the corresponding value $\sqrt{f(w_*)}$, we obtain a holomorphic map from the unit bidisk to the unit disk that vanishes at the origin. The Schwarz lemma and the compactness of $E$ then imply $|f(w)|\le C_E f(w_*)$, with $C_E$ independent of the spectral parameters. Combining this bound with \eqref{eq:kerdb} in \eqref{eq:kernelf}, we obtain
\begin{equation}
|\cA(\lambda x,\lambda y,\lambda z;p_1,p_2,p_3)|\le C_E\,\cA(1,1,\tfrac{2z}{1-z};p_1,p_2,p_3).
\end{equation}
Together with the vertex bound \eqref{eq:verhb}, this establishes \eqref{eq:specintb}.

To establish the integrability of the right-hand side of \eqref{eq:specintb}, we define
\begin{equation}
\begin{split}
I_z\equiv{}&\int_0^\infty\dd p_1\,\dd p_2\,\dd p_3\,\cA(1,1,\tfrac{2z}{1-z};p_1,p_2,p_3)\\
&\quad\times V_0(1;p_2,p_3)V_0(1;p_1,p_3)V_0(\tfrac{2z}{1-z};p_1,p_2).
\end{split}
\label{eq:anaref}
\end{equation}
At the reference momenta, $\chi_{i,*}\ge1$, and the integral representation \eqref{eq:kernelf} gives
\begin{equation}
0<\cA(1,1,\tfrac{2z}{1-z};p_1,p_2,p_3)\le\frac{1}{32\pi}.
\end{equation}
For a given order of the parameters $0<p_1<p_2<p_3$, the angular representation \eqref{eq:vertang} can be used to bound the vertex functions as
\begin{equation}
V_0(s;p,p')\le\frac{\sqrt{2}}{\min(1,s^2)(1+p_1)[1+(p-p')^2]}.
\end{equation}
Applying these bounds and summing over all the six orderings, we obtain
\begin{equation}
\begin{split}
I_z&\le\frac{3\sqrt{2}\pi}{64}\max\left\{1,\frac{(1-z)^2}{4z^2}\right\}.
\end{split}
\end{equation}
This establishes the integrability of the right-hand side of \eqref{eq:specintb}.

Since the prefactor $-\lambda^3xyz/8$ in \eqref{eq:Slam} is also bounded on $E$, the spectral representation shares an integrable majorant uniformly on every compact subset of $\mathbb C_+^2$. Together with the analyticity of the integrand established in Sec.~\ref{sec:anacont}, this implies the joint analyticity of $\mathcal S_z(x;\lambda)$ in $x$ and $\lambda$ throughout the region \eqref{eq:fracrhp}.

\bibliography{triangle.bib}
\bibliographystyle{utphys}
\end{document}